\documentclass[a4paper,11pt]{article}
\pdfoutput=1

\usepackage{jheppub}
\usepackage{graphicx} 
\usepackage{mathrsfs}
\usepackage{amsmath,amsthm}
\usepackage{amssymb}
\usepackage{amsfonts}
\usepackage[utf8]{inputenc}
\usepackage[dvipsnames]{xcolor}
\usepackage[all]{xy}
\usepackage{bm}
\usepackage{aliascnt}
\usepackage[capitalize]{cleveref}
\usepackage{mathtools}
\usepackage[toc,page]{appendix}
\usepackage{tikz}
\usetikzlibrary{
  decorations.pathreplacing,
  arrows.meta,
  positioning,
  calc
}

\numberwithin{equation}{section}
\numberwithin{figure}{section}
\numberwithin{table}{section}
\newtheorem{theorem}{Theorem}[section]
\newaliascnt{proposition}{theorem}
\newtheorem{proposition}[proposition]{Proposition}
\aliascntresetthe{proposition}
\newaliascnt{lemma}{theorem}
\newtheorem{lemma}[lemma]{Lemma}
\aliascntresetthe{lemma}
\newaliascnt{corollary}{theorem}
\newtheorem{corollary}[corollary]{Corollary}
\aliascntresetthe{corollary}
\newaliascnt{definition}{theorem}
\newtheorem{definition}[definition]{Definition}
\aliascntresetthe{definition}
\theoremstyle{remark}
\newaliascnt{remark}{theorem}
\newtheorem{remark}[remark]{Remark}
\aliascntresetthe{remark}
\allowdisplaybreaks

\newcommand{\rmi}{\mathsf{i}}
\newcommand{\GICAR}{\mathrm{GICAR}}
\newcommand{\CAR}{\mathrm{CAR}}
\newcommand{\Tr}{\operatorname{Tr}}
\newcommand{\tr}{\operatorname{tr}}
\newcommand{\normtwo}[1]{\lVert #1\rVert_{2}}
\newcommand{\vnotimes}{\mathbin{\overline{\otimes}}} 
\DeclareSymbolFont{sfgreek}{OML}{cmbrm}{m}{it}
\DeclareMathSymbol{\sbeta}{\mathord}{sfgreek}{"0C}
\DeclareMathSymbol{\smu}{\mathord}{sfgreek}{"16}

\title{Emergent Spacetime as Emergent Type \texorpdfstring{III$_1$}{III1}: \\
    A Free-Fermion Study}
\author[a]{Vaibhav Gautam,}
\author[a]{Victoria Venken,}
\author[a,b,c,d]{ Masahito Yamazaki,}
\author[a]{ Mengyang Zhang}

\affiliation[a]{
    Kavli Institute for the Physics and Mathematics of the Universe,\\
    UTIAS, University of Tokyo, Kashiwa, Chiba 277-8583, Japan
    }
\affiliation[b]{
    Graduate School of Physics,
    University of Tokyo, Tokyo 113-0033, Japan
    }
\affiliation[c]{
    Trans-Scale Quantum Science Institute,
    University of Tokyo, Tokyo 113-0033, Japan
    }
\affiliation[d]{
    Center for Interdisciplinary Theoretical and Mathematical Sciences, RIKEN, Saitama 351-0198, Japan
    }

\emailAdd{vaibhav.gautam@ipmu.jp}
\emailAdd{victoria.venken@ipmu.jp}
\emailAdd{masahito.yamazaki@ipmu.jp}
\emailAdd{mengyang.zhang@ipmu.jp}

\preprint{
	\begin{flushright}
		RIKEN-iTHEMS-Report-26
	\end{flushright}
}

\abstract{
We propose using the type classification of von Neumann algebras to
study how spacetime emerges from matrix degrees of freedom. At finite
$N$, the full observable algebras of matrix models are of type I, whereas local
algebras in relativistic quantum field theory are of type III$_1$ under
broad assumptions. Motivated by the free fermion description of $c=1$
matrix quantum mechanics, we show how a type III$_1$ factor arises from
free fermions in the large-$N$ limit. The construction has three steps. First, the large-$N$ limit of the normalized trace at
fixed filling fraction, strictly between zero and one, yields the
hyperfinite type II$_1$ factor. Second, for one-particle Hamiltonians
with a scale-free spectrum, including the inverted harmonic oscillator,
the crossed product by time translations is a type II$_\infty$ factor.
Third, rescaling the energy induces a trace-scaling flow on this
factor, and the crossed product by this flow is the hyperfinite type
III$_1$ factor. We discuss how the two crossed products might relate to
the emergence of time and space in the collective field theory.
}

\begin{document}

\maketitle

\section{Introduction}
\label{sec:intro}

Whether and how spacetime emerges from more fundamental degrees of
freedom is a longstanding question in quantum gravity. One of the most concrete settings for this question is provided by matrix models,
whose fundamental degrees of freedom are $N\times N$ matrices. The
basic idea is that in the large-$N$ limit the matrices describe a
``noncommutative geometry'' \cite{MR1303779}, from which a spacetime
emerges as a suitable ``commutative part.'' This idea goes back
to the matrix regularization of membranes \cite{deWit:1988wri} and to
fuzzy spaces \cite{Madore:1991bw}, and has been developed extensively
in the context of the BFSS \cite{Banks:1996vh} and IKKT
\cite{Ishibashi:1996xs} matrix models; see
\cite{Banks:1997mn,Taylor:2001vb} for reviews. Noncommutative
geometries arise as backgrounds of these models, with fluctuations
described by noncommutative gauge theories
\cite{Connes:1997cr,Seiberg:1999vs,Aoki:1999vr}. It has been argued that
spacetime, together with its diffeomorphisms, emerges from the
distribution and dynamics of the matrix eigenvalues
\cite{Aoki:1998vn,Iso:1999xs,Nishimura:2001sx,Kim:2011cr}. The
emergent geometry and gravity of matrix configurations have been
studied from various other viewpoints; see e.g.\
\cite{Berenstein:2005aa,Steinacker:2010rh,Berenstein:2012ts,Ishiki:2015saa,Han:2019wue,Brahma:2022dsd,Gautam:2022akq,Gautam:2024zsj}.

In the literature on matrix models, the emergent spacetime coordinates
are often identified with suitable combinations of matrix entries.
These identifications depend on the choice of matrix variables, so one
would like a more intrinsic criterion for when a spacetime has emerged.

In this paper we propose using the type classification of von Neumann
algebras as such a criterion. At a minimum, an emergent spacetime should admit a quantum field
theory (QFT) in a suitable limit. In the
operator-algebraic approach to QFT, one associates a von Neumann
algebra to each spacetime region, and under very general assumptions
the local algebras are hyperfinite factors of type III$_1$
\cite{Buchholz:1986bg}. The relevant notions are summarized in
\cref{app:types}. On the other hand, the algebra of all observables of
$N\times N$ matrix quantum mechanics, acting on either the full Hilbert space or
the singlet sector, is of type I. This suggests a
necessary condition for spacetime to emerge from a matrix model:
a type III$_1$ factor must arise as a limit of type I algebras.
Constructing such a limit requires more care than simply taking
$N$ to infinity. See
\cite{Gesteau:2024dhj} for a related discussion of the
emergence of non-type-I factors from matrix models,
\cite{Witten:2021unn,Chandrasekaran:2022cip} for the role of crossed
products in relating type III and type II algebras in gravity (see also
\cite{Soni:2023fke} for a type I analogue), and
\cite{Leutheusser:2021frk,Leutheusser:2022bgi} for the emergence of time
and space from type III$_1$ algebras in holography.

Our motivation comes from a particularly simple model of emergent space, the
matrix quantum mechanics (MQM) of a single Hermitian matrix in an
inverted harmonic potential. Using the collective field formalism of
Jevicki and Sakita \cite{Jevicki:1979mb}, Das and Jevicki
\cite{Das:1990kaa} showed that the singlet sector of this model,
which is equivalent to a system of $N$ free fermions, gives rise to a
two-dimensional field theory describing $c=1$ string theory. After a change of
variables, the eigenvalue coordinate becomes the time-of-flight
coordinate, which parametrizes an emergent spatial direction. Operator-algebraic
aspects of this model have been discussed recently in
\cite{B25}; see also \cite{HM15,DP23,CGPV26} for studies of entanglement entropy.

\begin{figure}[htbp]
    \centering
    \begin{tikzpicture}[
            node distance=2.8cm and 4.8cm,
            every node/.style={font=\large},
            arrow/.style={-{Latex[length=2.5mm]},thick}
        ]
        \node[align=center] (I) {$\mathscr{A}_N$\\ ($\mathrm{Type~I}$)};
        \node[right=of I, align=center] (II1) {$\mathscr{R}_\nu$ \\ ($\mathrm{Type~II}_{1}$)};
        \node[below=of II1, align=center] (IIinf) {$\mathscr{N}_\nu =\mathscr{R}_\nu\rtimes_\alpha \mathbb{R}_{t}$\\ ($\mathrm{Type~II}_{\infty}$)};
        \node[below=of I, align=center] (III1)
        {$\mathscr{M}_\nu=\mathscr{N}_\nu\rtimes_\theta \mathbb{R}_s$\\
            $(\mathrm{Type~III}_{1})$};
        \draw[arrow]
        (I) -- node[above] {$N\to\infty$} (II1);
        \draw[arrow]
        (II1) -- node[right] {$\rtimes_\alpha\,\mathbb{R}_{t}$} (IIinf);
        \draw[arrow]
        (IIinf) -- node[below] {$\rtimes_\theta\,\mathbb{R}_{s}$} (III1);
        \draw[arrow,dashed]
        (I) -- (III1);
        \draw[arrow,dotted]
        (III1) to[bend left=22] node[above] {$\rtimes_{\hat\theta}\,\mathbb{R}$} (IIinf);
    \end{tikzpicture}
    \caption{The type III$_1$ factor is obtained in three steps, starting
        from the algebra $\mathscr A_N$ of observables of $N$ fermions. After the
        large-$N$ limit at fixed filling fraction $\nu$, we encounter two
        crossed products: the first by time translations $\mathbb R_t$
        generated by the one-particle Hamiltonian, and the second by the
        trace-scaling flow $\mathbb R_s$ of energy scale transformations. In the
        $c=1$ model, the latter is heuristically related to translations along
        the emergent spatial (time-of-flight) direction
        (\cref{sec:interpretation}). The dotted arrow indicates Takesaki
        duality: up to stabilization, $\mathscr N_\nu$ is recovered from
        $\mathscr M_\nu$ as the crossed product by the dual action
        $\hat\theta$ \eqref{eq:N_from_M}.}
    \label{fig:square}
\end{figure}
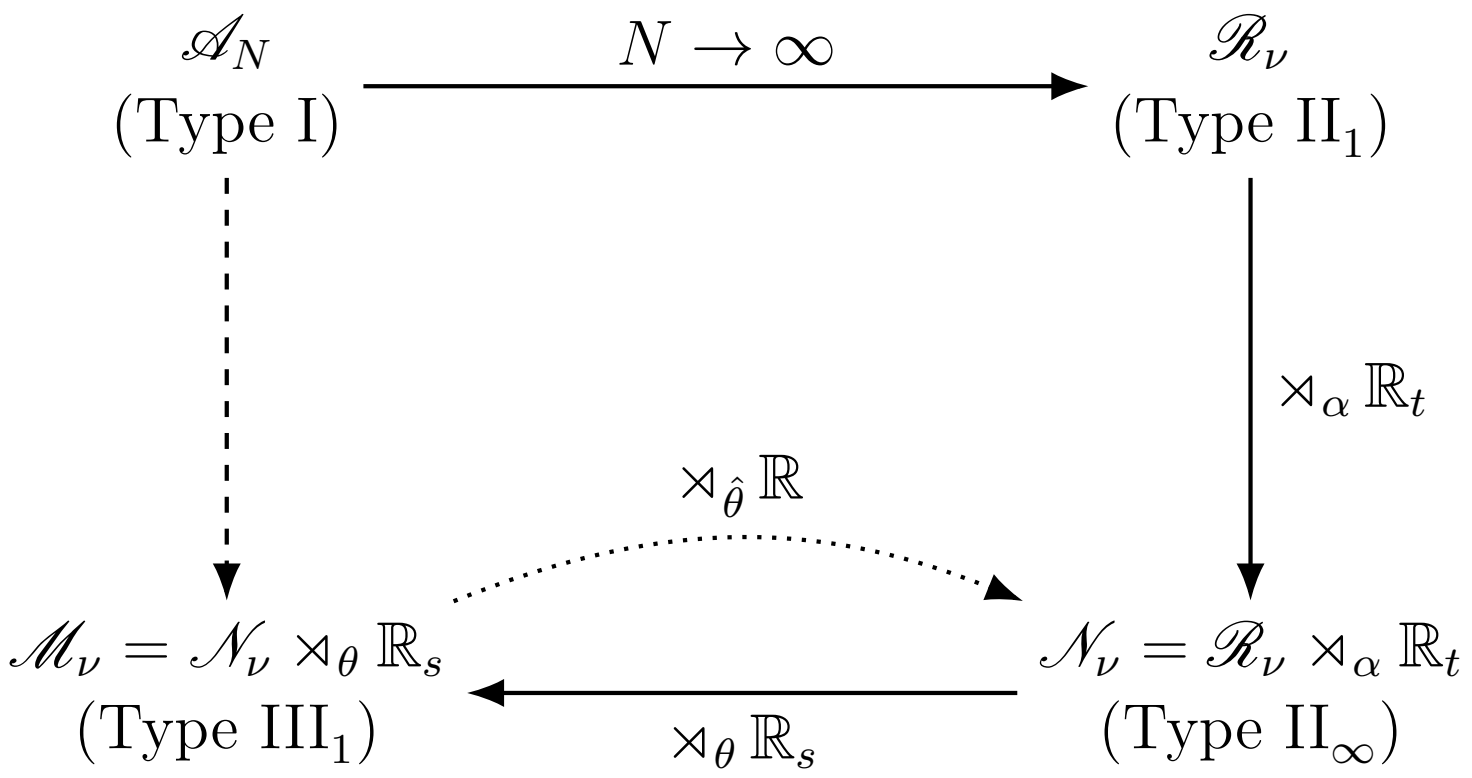

Guided by this example, we ask how a type III$_1$ factor can arise
from systems of $N$ free fermions in the large-$N$ limit. We do not
attempt to derive the collective field theory from operator algebras.
Instead, we consider general free fermion systems, described by the
gauge-invariant subalgebra (GICAR algebra) of the algebra of canonical
anticommutation relations (CAR). We show that the passage
from type I to type III$_1$ proceeds in three steps, summarized in
\cref{fig:square}.
\begin{enumerate}
    \item \emph{Large-$N$ limit.} The large-$N$ limit of the normalized
          trace on the $N$-fermion sector of a finite-mode truncation at fixed filling fraction $0<\nu<1$
          defines a tracial state $\tau_\nu$ on the GICAR algebra. The associated
          von Neumann algebra $\mathscr R_\nu$ is the hyperfinite type II$_1$
          factor (\cref{prop:II1}).
    \item \emph{Time evolution.} For a one-particle Hamiltonian $h$ with
          purely absolutely continuous spectrum equal to $\mathbb R$ or $[0,\infty)$, with uniform
          multiplicity (\cref{ass:h}), such as the inverted harmonic oscillator,
          the time evolution $\alpha$ on $\mathscr R_\nu$ is ergodic and has
          full Connes spectrum. Consequently, the crossed product
          $\mathscr N_\nu=\mathscr R_\nu\rtimes_\alpha\mathbb R$ is a type II$_\infty$
          factor (\cref{thm:IIinf}).
    \item \emph{Scale transformations.} Rescaling the energy induces a
          one-parameter group of automorphisms $\theta_s$ on $\mathscr N_\nu$.
          These automorphisms scale the trace $\tilde\tau_\nu$ of
          $\mathscr N_\nu$ according to
          $\tilde\tau_\nu\circ\theta_s=e^{-2s}\tilde\tau_\nu$. The second crossed product
          $\mathscr M_\nu=\mathscr N_\nu\rtimes_\theta\mathbb R$ is the
          hyperfinite type III$_1$ factor (\cref{thm:III1}).
\end{enumerate}
These results depend on the $c=1$ model only through the spectral
properties of $h$. In this model, it is tempting to relate the
two crossed products to the emergent time and space of the collective
field theory: the first adjoins the generator of time translations,
and the second implements a change in the energy scale, which in the
double-scaled MQM is related to a change of the Fermi level and hence,
via the shift of the Liouville zero mode, to a translation in the
time-of-flight coordinate. We
discuss this heuristic relation, as well as its limitations, in
\cref{sec:interpretation}.

The rest of this paper is organized as follows. In \cref{sec:c1} we
review the $c=1$ MQM and its collective field description, which
motivate our analysis, and formulate the operator-algebraic question.
In \cref{sec:largeN} we introduce the CAR and GICAR algebras, construct
the large-$N$ algebra, and prove that it is a hyperfinite type II$_1$
factor. In \cref{sec:cross_1} we construct the first crossed product
using time translations. In \cref{sec:cross_2} we construct the second
using the trace-scaling flow and discuss its heuristic relation to the
collective field. We conclude in \cref{sec:discussion}
with a discussion of the inverse construction via Takesaki duality and
of open questions, including the extension to the BFSS and IKKT matrix
models.
Appendix \ref{app:OA} collects background material on operator algebras, and
Appendix \ref{App: IHO} summarizes the spectral properties of the inverted
harmonic oscillator.

Readers mainly interested in the mathematics may skip \cref{sec:c1},
which provides the physical motivation and is not used in the proofs.
The main mathematical results are presented in
\cref{sec:largeN,sec:cross_1,sec:cross_2} up to \cref{thm:III1} and
can be summarized as follows. Let $\mathcal A$ be the GICAR algebra
over a separable infinite-dimensional Hilbert space $\mathfrak h$, let
$\tau_\nu$, $0<\nu<1$, be the restriction to $\mathcal A$ of the
gauge-invariant quasi-free state with one-particle density $\nu\mathbf
1$, and let $\alpha$ be the flow of Bogoliubov automorphisms generated
by a self-adjoint operator $h$ on $\mathfrak h$ whose spectrum is
$\mathbb R$ or $[0,\infty)$, purely absolutely continuous and of
uniform multiplicity. Then the Gelfand--Naimark--Segal (GNS) von Neumann algebra $\mathscr R_\nu$
of $\tau_\nu$ is the hyperfinite II$_1$ factor, $\mathscr
R_\nu\rtimes_\alpha\mathbb R$ is the hyperfinite II$_\infty$ factor,
and the Bogoliubov automorphisms that rescale $h$ induce on it a
trace-scaling flow whose crossed product is the hyperfinite type III$_1$
factor. The type II$_1$ statement is known from the classification of
traces on the GICAR algebra \cite{VershikKerov:1987}, and we include a
proof for completeness. We use standard results of Connes, Takesaki
and Haagerup without proof; the background is summarized in
Appendix \ref{app:OA}. \cref{sec:interpretation,sec:discussion} are mainly
heuristic. By the ``large-$N$ limit'' we mean the limit of normalized traces in
\cref{lem:largeN}.

The Lean~4 formalization \cite{LeanRepo} constructs the tracial GNS
algebra at fixed filling fraction and proves the kinematical results
of \cref{lem:largeN,prop:II1} without additional hypotheses. The dynamical results through
\cref{thm:III1} are proved under explicit hypotheses. These include
standard results in operator algebra theory, a realization of the CAR
observables in the concrete GNS algebra, the Wick formula for its
limit trace (\cref{lem:quasifree}), and the time evolution, its unitary
implementation, and the lift of one-particle unitaries by second
quantization. The Lean code
was written by AI tools and has not been checked line by line by the
authors. The Lean kernel guarantees that the formal statements follow
from their hypotheses, but not that these statements and hypotheses
faithfully express those of the paper. The results of this paper do not
rely on the formalization.

\section{Motivation: \texorpdfstring{$c=1$}{c=1} matrix quantum mechanics}
\label{sec:c1}

In this section we review $c=1$ string theory, its dual matrix
quantum mechanics, and the collective field description, which form the
physical background of the operator-algebraic analysis in the following
sections. See e.g.\
\cite{K91,GM93,P94,M04} for reviews.

\subsection{A brief review of \texorpdfstring{$c=1$}{c=1} string theory}
The worldsheet theory of noncritical bosonic strings couples a matter
conformal field theory (CFT) of central charge $c_m$ to a Liouville CFT
of central charge $c_{\mathrm{L}} = 26-c_m$. Including the $bc$ ghosts
gives the total central charge $c = c_m+c_{\mathrm{L}}+c_{bc} = 0$,
so the worldsheet Weyl anomaly vanishes. We take the matter field to be
a free scalar $X$ with central charge $c_m=1$. The worldsheet action is
\begin{equation}
    \label{eqn:ceq1ws}
    \begin{aligned}
        S_{\text{ws}} & =  S_{\text{free-scalar}}^{c=1}+S_{\text{Liouville}}^{c=25}+S_{\text{ghost}}                                                                                       \\
                      & =            \frac{1}{4\pi}\int d^2\sigma\,\sqrt{\hat{\gamma}}((\hat{\partial} X)^2+(\hat{\partial}\phi)^2+Q\hat{R}\phi+4\pi \smu e^{2b\phi}) +S_{\text{ghost}}\;.
    \end{aligned}
\end{equation}
We set $\alpha'=1$ and denote the worldsheet metric and its Ricci
scalar by $\hat{\gamma}$ and $\hat{R}$, respectively. Requiring the
matter and Liouville central charges to sum to 26 fixes the Liouville
background charge $Q=b+1/b$ to $Q=\sqrt{\frac{25-c_m}{6}}=2$ ($b=1$).
The action \eqref{eqn:ceq1ws} describes $c=1$ string theory.

Equivalently, the $c=1$ worldsheet theory is a sigma model expanded
around a closed-string background specified by the metric, dilaton, and
tachyon profiles,
\begin{equation}
    \label{eqn:stringbg}
    g^{\text{BG}}_{\mu\nu}(x) = \eta_{\mu\nu},\quad \Phi^{\text{BG}}(x) = \Phi_0+2x^1,\quad T^{\text{BG}}(x)= \smu e^{2x^1}\;,
\end{equation}
where the target space is two-dimensional Minkowski space with
coordinates $(x^0,\,x^1)$. We identify the free scalar $X$ and the
Liouville field $\phi$ in \eqref{eqn:ceq1ws} with $x^0$ and $x^1$,
respectively. Since $x^0$ is timelike, the kinetic term for $X$ in
the worldsheet action must change sign. The constant $\Phi_0$ fixes
the effective string coupling at $x^1=0$ to $g_{\text{str}}^0 = e^{\Phi_0}$.
The tachyon condenses with profile $T^{\text{BG}}(x)$.

The tree-level low-energy effective action in the string frame is
\begin{equation}
    \label{eqn:stringEFT}
    S_{\text{tree-level}}=\int d^2x\,\sqrt{-g}\,e^{-2\Phi}(R+4(\nabla\Phi)^2+16-(\nabla T)^2-2V(T))\;,
\end{equation}
where the potential of the tachyon field $T(x)$ admits a series expansion
\begin{equation}
    \label{eqn:potentialT}
    V(T)=-2T^2+c_3 T^3+c_4 T^4+\cdots
\end{equation}
for small $T$. The coefficient of the term of order $n$ can be computed from the
worldsheet path integral with $n$ tachyon vertex operators. The string
coupling $g_{\text{str}}$ controls the size of higher-genus corrections. The
effective description \eqref{eqn:stringEFT} thus requires both
$g_{\text{str}}\ll1$ and small $T(x)$. Both conditions hold as
$x^1\rightarrow -\infty$. With the metric and dilaton held fixed, the
linearized tachyon equation is
$\Box T-2\nabla\Phi\cdot\nabla T+4T=0$, where the last term comes from
the quadratic potential in \eqref{eqn:potentialT}. The profile
$T^{\text{BG}}(x)=\smu e^{2x^1}$ solves this linearized equation.
Corrections from nonlinear terms and backreaction can be computed
order by order \cite{NP94}.

In this weakly coupled region, the low-energy effective action describes
a single scalar field, the tachyon, propagating in an emergent
two-dimensional Minkowski spacetime. We next review how the same
scalar field theory arises from the collective field description of
the $c=1$ MQM in the double-scaling limit.
The MQM provides an open-string description of the $c=1$ string.

A shift of the Liouville zero mode $\phi\to\phi-s$ can be
compensated by $\smu\to e^{2s}\smu$ in the interaction term $\smu e^{2\phi}$
of \eqref{eqn:ceq1ws}, while the linear dilaton term shifts the action
by a multiple of the Euler characteristic of the worldsheet, i.e.\
rescales the string coupling. Hence a change of $\smu$ is equivalent to a
translation in the Liouville direction together with a rescaling of the
string coupling. This zero-mode argument fixes the $\smu$-dependence of
string amplitudes; for instance, the genus-$g$ partition function scales
as $\smu^{2-2g}$ up to logarithms, so that the effective string coupling
is $g_{\mathrm{str}}\sim1/\smu$. This is the KPZ scaling
\cite{Knizhnik:1988ak,David:1988hj,Distler:1988jt}; see also
\cite{Seiberg:1990eb}.

\subsection{Double-scaling limit of the \texorpdfstring{$c=1$}{c=1} MQM}
$c=1$ string theory has a dual description in terms of $(0+1)$-dimensional MQM with the action
\begin{equation}
    \label{eqn:mqmaction}
    S_{\text{MQM}} = N\beta \int dt\, \text{Tr}\left(\frac{1}{2}\dot{M}^2-V(M)\right)\;,
\end{equation}
where $M$ is an $N\times N$ Hermitian matrix and $V(M)$ is the corresponding potential. The parameter $\beta$ is the coupling of the theory, and $\text{Tr}$ stands for the unnormalized trace. Our discussion focuses on the universal behavior of the potential $V(M)$ in the double-scaling limit. The connection between $c=1$ strings and this MQM is motivated by the discretization of the two-dimensional worldsheet path integral \cite{K91,GM93,P94,M04}, which can be formulated in terms of the Feynman diagrams of the MQM \eqref{eqn:mqmaction}.

The Hamiltonian of the MQM is invariant under the global $\mathrm{U}(N)$ transformation
\begin{equation}
    \label{eqn:unaction}
    M(t)\rightarrow U M(t) U^\dagger\;,\qquad U\in\mathrm{U}(N)\;.
\end{equation}
To separate the eigenvalues from the angular degrees of freedom, we write
\begin{equation}
    \label{eqn:decompM}
    M(t)= \Omega(t)\Lambda(t)\Omega^\dagger(t)\;,
\end{equation}
where $\Lambda(t)$ is the diagonal matrix of eigenvalues
$(\lambda_i)_{i=1,\dots,N}$ of $M(t)$ and $\Omega(t)\in\mathrm{U}(N)$.
The unordered set of eigenvalues is invariant under the global $\mathrm{U}(N)$ symmetry.
The angular variables enter the action only through the positive
quadratic kinetic term in \eqref{eqn:mqmaction}. Angular excitations
therefore raise the energy, so the ground state lies in the singlet
sector. The singlet-sector Hamiltonian acting on antisymmetric
wave functions is
\begin{equation}
    \label{eqn:singhamiltonianMQM}
    H_{\text{singlet}} = N\beta\sum_{i=1}^N\left(-\frac{1}{2(N\beta)^2}\frac{\partial^2}{\partial \lambda_i^2}+V(\lambda_i)\right)\;,
\end{equation}
which describes $N$ noninteracting nonrelativistic fermions in the
potential $V(\lambda)$.

At finite $N$ and $\beta$, the fermions in the ground state occupy the
lowest $N$ one-particle energy levels. We denote the highest occupied
level by $N\beta E_F$, so that $E_F$ is the Fermi energy in the units of
the expression inside the parentheses in \eqref{eqn:singhamiltonianMQM}.
To recover the continuum worldsheet theory, we
expand the potential about a local maximum,
\begin{equation}
    \label{eqn:Vmax}
    V(\lambda) = E_c-\frac{1}{2}\lambda^2+\cdots\;,
\end{equation}
where we have placed the maximum at $\lambda=0$ without loss of
generality. We take $N\to\infty$ and tune $\beta$ toward its critical
value $\beta_c$ so that $E_F$ approaches $E_c$ while
$\smu \coloneqq N\beta(E_c-E_F)$ remains fixed. We identify $\smu$
with the renormalized worldsheet cosmological constant in
\eqref{eqn:ceq1ws}. In this double-scaling limit \cite{P94}, the
Hamiltonian measured relative to the Fermi energy takes the form
\begin{equation}
    \label{eqn:singlethamiltonian}
    H_{\text{singlet}}-N\beta E_F\,\hat N
    = \int d\lambda\, \left(\frac{1}{2}\frac{d\Psi^\dagger}{d\lambda}\frac{d\Psi}{d\lambda}-\frac{1}{2}\lambda^2\Psi^\dagger\Psi +\smu\Psi^\dagger\Psi\right)\;,
\end{equation}
after the rescalings $\lambda\rightarrow \sqrt{N\beta}\lambda$ and $\Psi\rightarrow (N\beta)^{-1/4}\Psi$. Here $\Psi(\lambda)$ is the second-quantized fermion field, $\{\Psi(\lambda),\Psi^\dagger(\lambda')\}=\delta(\lambda-\lambda')$, and $\hat N$ is the fermion number operator, which equals $N$ on the fixed-$N$ sector. The shift subtracts $N\beta E_F$ per particle, or $N^2\beta E_F$ in total on that sector. This Hamiltonian describes free fermions moving in an inverted harmonic oscillator potential. In the conventional one-sided description, the Fermi sea is filled on the positive-$\lambda$ side\footnote{There is also a correspondence between two-dimensional type 0B strings and the MQM \cite{TT03,DKKMM03}, where the fermions fill both sides of the potential equally.} up to the Fermi level $-\smu$, with energies measured from the potential maximum. We expand $\Psi(\lambda)$ in the corresponding energy eigenfunctions $\Psi_E$ as
\begin{equation}
    \Psi(\lambda)=\int dE\, a_E \Psi_E(\lambda)\quad (\lambda>0)\;,
\end{equation}
where $a_E$ annihilates a fermion with unshifted IHO energy $E$,
measured from the potential maximum. The ground state $|\text{GS};\smu\rangle$ is then defined as
\begin{equation}
    \label{eqn:Fermisea}
    \begin{cases}
        a_E|\text{GS};\smu\rangle = 0         & E>-\smu\;, \\
        a_E^\dagger|\text{GS};\smu\rangle = 0 & E<-\smu\;.
    \end{cases}
\end{equation}
\subsection{Collective field description of the \texorpdfstring{$c=1$}{c=1} MQM}
\label{sec:collective}
In the double-scaling limit, the singlet sector of the $c=1$ MQM can be solved by introducing the collective field variable \cite{Das:1990kaa,P91,Jevicki:1979mb}
\begin{equation}
    \rho(\lambda,t)\coloneqq\sum_{i=1}^N \delta(\lambda-\lambda_i(t))=\Psi^\dagger(\lambda,t)\Psi(\lambda,t)\;,
\end{equation}
which represents the fermion number density. In the semiclassical
description of the Fermi sea \eqref{eqn:Fermisea}, the leading density
in the classically allowed region is
\begin{equation}
    \rho_0(\lambda)\coloneqq
    \int_{-\sqrt{\lambda^2-2\smu}}^{\sqrt{\lambda^2-2\smu}}\frac{dp}{2\pi}
    = \frac{1}{\pi}\sqrt{\lambda^2-2\smu}\;,\qquad \lambda>\sqrt{2\smu}\;.
\end{equation}
The Fermi surface lies on the hyperbola in phase space
\begin{equation}
    \label{eqn:Fermi-surface}
    \frac{1}{2}(p_0^2(\lambda)-\lambda^2)=-\smu\;,
\end{equation}
where $p_{0\pm}(\lambda) = \pm\sqrt{\lambda^2-2\smu}$ are the momenta
at the two edges of the Fermi sea. Perturbations of the ground state
correspond to fluctuations of the classical Fermi surface. We
parametrize the shifts in the two momenta by $\eta_\pm(\lambda,t)$,
\begin{equation}
    p_{\pm}(\lambda,t)-p_{0\pm}(\lambda) = \sqrt{\pi}\eta_{\pm}(\lambda,t)/p_{0+}(\lambda)\;.
\end{equation}
We now change variables from the eigenvalue $\lambda$ and time $t$
to the target-space coordinates $(x^0,\,x^1)$ via the time-of-flight
transformation
\begin{equation}
    \label{eqn:time-of-flight}
    t=x^0,\quad\lambda = \sqrt{2\smu}\cosh{x^1},\quad p_{0\pm}(x^1) = \mp\sqrt{2\smu}\sinh{x^1}\;,
\end{equation}
with $x^1\leq 0$. Here $q\coloneqq -x^1\ge0$ is the time-of-flight
coordinate,
\begin{equation}
    \label{eq:q}
    \frac{dq}{d\lambda}=\frac{1}{\pi\rho_0(\lambda)}=\frac{1}{\sqrt{\lambda^2-2\smu}}\;,
\end{equation}
so $q$ measures the time it takes a classical fermion on the Fermi
surface to travel from the turning point $\lambda=\sqrt{2\smu}$ to
$\lambda$. Asymptotically,
\begin{equation}
    \label{eq:q_asymp}
    q = \log\lambda-\frac{1}{2}\log\smu+\frac{1}{2}\log 2+O(\smu/\lambda^2)\;,
    \qquad \lambda\to\infty\;,
\end{equation}
so at fixed large $\lambda$, rescaling $\smu\to e^{-2s}\smu$ shifts
$q\to q+s$ to leading order, in agreement with the Liouville zero-mode
shift discussed above. With the phase-space measure $d\lambda\,dp/(2\pi)$,
the cubic contribution before the change of coordinates is
$\int d\lambda\,[(\delta p_+)^3-(\delta p_-)^3]/(12\pi)$, where
$\delta p_\pm=p_\pm-p_{0\pm}$. Substituting the fluctuations and
changing to $x^1$ gives
\begin{equation}
    \label{eqn:fluchamiltonian}
    H_{\text{coll}} = \frac{1}{4}\int_{-\infty}^0 dx^1\, \left(\eta_+^2+\eta_-^2+\frac{\sqrt{\pi}}{3p^2_{0+}}(\eta_+^3-\eta_-^3)\right)\;.
\end{equation}
Introducing a two-dimensional scalar field $\varphi(x)$ and its
conjugate momentum $\pi_\varphi(x)$ through
\begin{equation}
    \eta_{\pm}(x) = \pi_{\varphi}(x)\pm \partial_1\varphi(x)\;,
\end{equation}
we obtain the Hamiltonian of a two-dimensional massless scalar field
with a cubic interaction,
\begin{equation}
    \label{eqn:hscalar}
    H_{\text{coll}}=\frac{1}{2}\int_{-\infty}^0 dx^1\,\left(\pi_{\varphi}^2+(\partial_1\varphi)^2+\frac{\sqrt{\pi}}{6p^2_{0+}}(6\pi_{\varphi}^2+2(\partial_1\varphi)^2)\partial_1\varphi\right)\;.
\end{equation}
The cubic terms are proportional to $1/p^2_{0+}$. As
$x^1\rightarrow -\infty$, the string coupling $g_{\text{str}}$ tends
to zero and the scalar field $\varphi(x)$ becomes free.
\subsection{Subregion algebra in the collective field description}
Since $p_{0+}^2=2\smu\sinh^2 x^1$, the cubic coupling tends to zero
as $\smu\to\infty$, uniformly on regions bounded away from $x^1=0$.
The expansion is singular at the turning point. We use a free massless
scalar with a reflecting Dirichlet boundary as the effective
half-space model. Within this description, the fixed-fermion-number
condition on the density fluctuation $\delta\rho\coloneqq\rho-\rho_0$ gives
\begin{equation}
    \int_{\sqrt{2\smu}}^\infty d\lambda\, \delta\rho(\lambda,t)=\frac{1}{\sqrt{\pi}}\int_{-\infty}^0dx^1\,\partial_1\varphi =0\;.
\end{equation}
With the additive constant fixed by $\varphi(-\infty)=0$, the
constraint gives $\varphi(0)=0$. This boundary condition is also
consistent with the large-$\smu$ limit of the exact S-matrix
\cite{MPR92}. The following proposition concerns the local
observables generated by derivatives of the scalar field.
\begin{proposition}\label{prop:half_line}
    Consider the vacuum representation of the current net of a free
    massless scalar on $M_-\coloneqq(-\infty,0]\times\mathbb R_t$ with
    the reflecting Dirichlet boundary condition at $x^1=0$.
    (i) The von Neumann algebra generated by the currents on the entire
    half-line $x^1\le0$ is $\mathcal B(\mathscr H)$, the algebra of all
    bounded operators on the Hilbert space $\mathscr H$ of the
    representation, which is a type I$_\infty$ factor.
    (ii) The algebra of an interval $(x_1,x_2)$ with $x_1<x_2<0$, i.e.\ of
    its causal diamond, is the hyperfinite type III$_1$ factor.
\end{proposition}

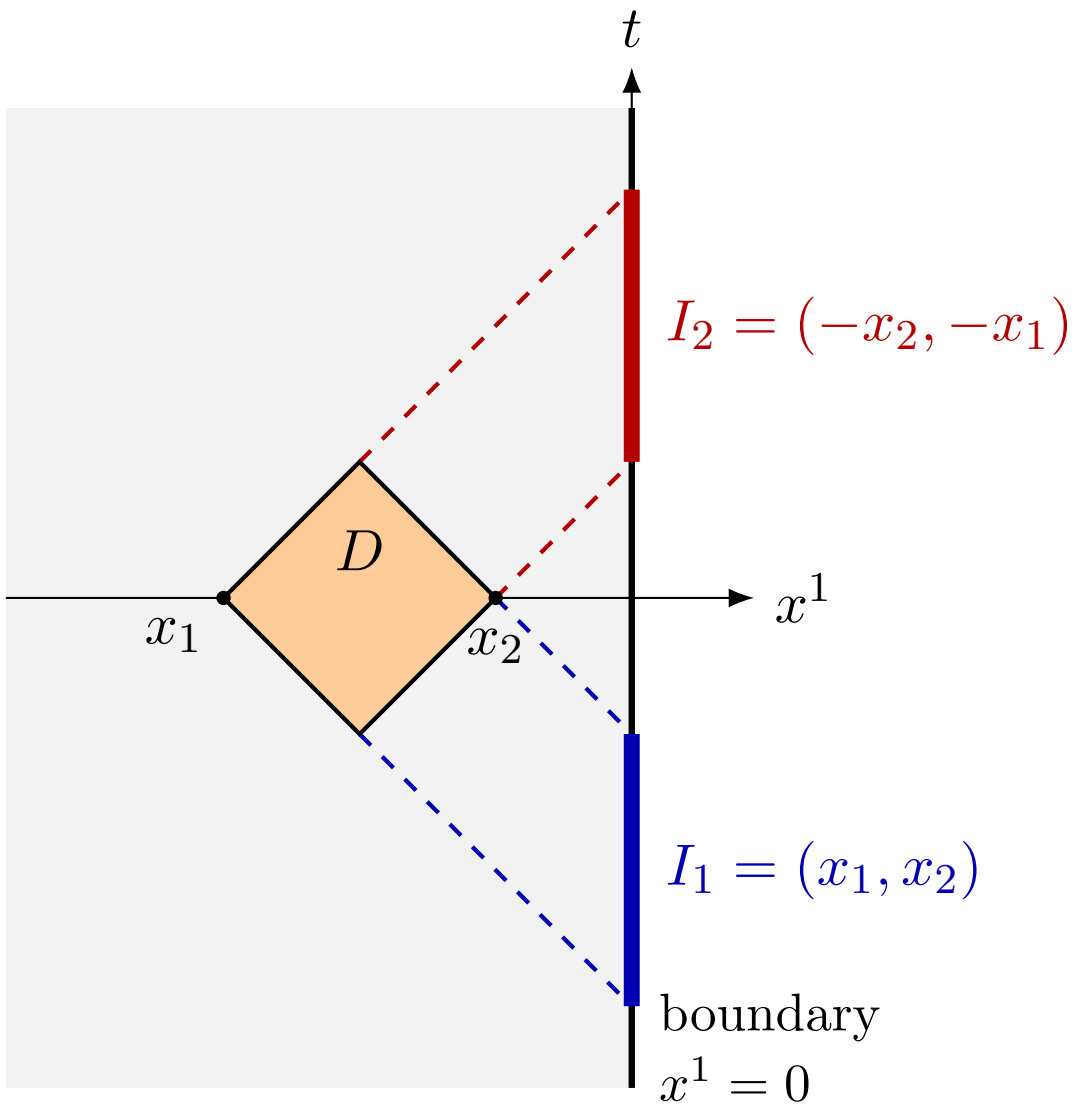
\begin{figure}[htbp]
    \centering
    \begin{tikzpicture}[scale=0.9,>=Latex]
        \fill[gray!10] (-4.6,-3.6) rectangle (0,3.6);
        \draw[->] (-4.6,0) -- (0.9,0) node[right] {$x^1$};
        \draw[->] (0,-3.6) -- (0,3.9) node[above] {$t$};
        \draw[very thick] (0,-3.6) -- (0,3.6);
        \node[right,align=left,font=\small] at (0.05,-3.3) {boundary\\ $x^1=0$};
        \draw[dashed,thick,blue!70!black] (-1,0) -- (0,-1);
        \draw[dashed,thick,blue!70!black] (-2,-1) -- (0,-3);
        \draw[dashed,thick,red!70!black] (-1,0) -- (0,1);
        \draw[dashed,thick,red!70!black] (-2,1) -- (0,3);
        \fill[orange!40] (-3,0) -- (-2,1) -- (-1,0) -- (-2,-1) -- cycle;
        \draw[thick] (-3,0) -- (-2,1) -- (-1,0) -- (-2,-1) -- cycle;
        \node at (-2,0.35) {$D$};
        \draw[line width=3pt,blue!70!black] (0,-3) -- (0,-1);
        \draw[line width=3pt,red!70!black] (0,1) -- (0,3);
        \node[right,blue!70!black] at (0.1,-2) {$I_1=(x_1,x_2)$};
        \node[right,red!70!black] at (0.1,2) {$I_2=(-x_2,-x_1)$};
        \fill (-3,0) circle (1.5pt) node[below left] {$x_1$};
        \fill (-1,0) circle (1.5pt) node[below=2pt] {$x_2$};
    \end{tikzpicture}
    \caption{The causal diamond $D$ of the interval $(x_1,x_2)$,
        $x_1<x_2<0$, in $M_-$. Projecting $D$ onto the boundary $x^1=0$
        along the two light-ray directions gives the intervals $I_1$
        (past-directed, blue) and $I_2$ (future-directed, red) of the
        boundary time axis. After reflection at the boundary, the left- and
        right-moving currents combine into a single chiral current on this
        axis, and the algebra of $D$ is generated by the chiral local
        algebras of $I_1$ and $I_2$. The two intervals are disjoint because
        $D$ does not touch the boundary.}
    \label{fig:diamond}
\end{figure}
The reflecting boundary condition relates the two light-ray currents
to a single chiral $\mathrm{U}(1)$ current \cite{Buchholz:1988bmt}.
On the entire spatial half-line, their light-ray coordinates cover the
two halves of the chiral line. The temporal and spatial derivatives give
the sum and difference of these currents, so the half-line algebra
contains the current algebras on both halves. By strong additivity
of the chiral current net \cite{Buchholz:1990ew} they generate the global chiral algebra,
which acts irreducibly in its vacuum representation. This proves (i).
For (ii), in the boundary net generated by the two light-ray currents
\cite{LongoRehren:2004,LW11}, the algebra of a causal diamond
strictly inside $M_-$ is the von Neumann algebra
$\mathcal A(I_1)\vee\mathcal A(I_2)$ generated by the chiral local
algebras $\mathcal A(I_1)$ and $\mathcal A(I_2)$, where
$I_1\coloneqq(x_1,x_2)$ and $I_2\coloneqq(-x_2,-x_1)$ are its two light-ray
projections onto the boundary (\cref{fig:diamond}), which are disjoint
for $x_2<0$. The chiral local algebras
$\mathcal A(I)$ are hyperfinite type III$_1$ factors
\cite{Gabbiani:1993}, and by the split property
$\mathcal A(I_1)\vee\mathcal A(I_2)\simeq\mathcal A(I_1)\vnotimes
    \mathcal A(I_2)$ \cite{Kawahigashi:2001klm}, which is again the
hyperfinite type III$_1$ factor. The proposition fixes the choice of
current observables. A net that also includes Weyl operators for
the undifferentiated scalar can have additional operators in the
diamond algebra.

\subsection{The operator-algebraic question}
\label{sec:question}

We now formulate the question addressed in this paper. At
finite $N$, the singlet sector is described by $N$ fermions, and its
full observable algebra $\mathcal B(\Lambda^N\mathfrak h)$ is of type I.
Here $\Lambda^N\mathfrak h$ is the space of antisymmetric wave functions
of $N$ fermions with one-particle space $\mathfrak h$ (\cref{sec:CAR}).
In the free half-space description of the collective field,
\cref{prop:half_line} gives type III$_1$ for the local current algebras
and type I$_\infty$ for the algebra of the whole time slice. The latter is
consistent with the fact that the Fermi sea is a pure quasi-free state,
whose GNS representation of the CAR algebra is irreducible.

This raises the question: \emph{how can a type III$_1$ factor arise from
    the type I algebras of a system of $N$ fermions in the large-$N$ limit,
    and how are time and space directions encoded in its construction?}
In the following sections we do not attempt to derive the collective
field theory itself. Instead, we study this question for general
systems of free fermions: we
construct the sequence of algebras of \cref{fig:square} for any
one-particle Hamiltonian with a scale-free spectrum (\cref{ass:h}), of which the inverted harmonic oscillator is an example. We
return to the relation with the collective field in
\cref{sec:interpretation}.

\section{Large \texorpdfstring{$N$}{N} limit: a type II\texorpdfstring{$_1$}{1} factor}
\label{sec:largeN}

We now turn to the algebra of fermion observables and its large-$N$
limit. We first introduce the CAR and GICAR algebras, the
operator-algebraic language for free fermions, and explain their
physical meaning.

\subsection{Fermions and the CAR algebra}
\label{sec:CAR}
Let $\mathfrak h$ be the one-particle Hilbert space. In this section $\mathfrak h$ is a general separable Hilbert
space, unless we explicitly specialize to the $c=1$ MQM, where
$\mathfrak h=L^2(\mathbb R,d\lambda)$ is the space of wave functions of
a single eigenvalue. The states of an arbitrary number of fermions form
the fermionic Fock space
\begin{equation}
    \mathcal{F}_-(\mathfrak h)=\Lambda\mathfrak h\coloneqq\bigoplus_{n\ge0}\Lambda^n\mathfrak h\;,
    \qquad \Lambda^0\mathfrak h=\mathbb C\;,
\end{equation}
where $\Lambda^n\mathfrak h$ is the space of totally antisymmetric
$n$-fermion states. For a one-particle state $f\in\mathfrak h$, the
creation operator $a^*(f)$ adds a fermion in the state $f$,
\begin{equation}
    a^*(f)\,(f_1\wedge\cdots\wedge f_n)=f\wedge f_1\wedge\cdots\wedge f_n\;,
    \qquad f_1,\dots,f_n\in\mathfrak h\;,
\end{equation}
and its adjoint, the annihilation operator $a(f)\coloneqq a^*(f)^*$,
removes a fermion in the state $f$. The map $f\mapsto a^*(f)$ is
linear and $f\mapsto a(f)$ is antilinear. These operators satisfy the
canonical anticommutation relations (CAR)
\begin{equation}
    \label{eq:CAR}
    \{a(f),a(g)\} = 0 = \{a^*(f),a^*(g)\}\;, \qquad
    \{a(f),a^*(g)\} = (f,g) \mathbf{1}\;,
\end{equation}
where $(f,g)$ is the inner product of $\mathfrak h$, antilinear in the
first argument, and $\mathbf 1$ is the identity.

Unlike their bosonic counterparts, the operators $a(f)$ and $a^*(f)$ are
bounded on the Fock space. We use the same symbol for two different norms:
$\|f\|\coloneqq(f,f)^{1/2}$ is the norm of the vector $f$ in
$\mathfrak h$, while $\|A\|$ is the operator norm of an operator $A$,
i.e.\ the supremum of $\|A\xi\|$ over unit vectors $\xi$ in the Hilbert
space on which $A$ acts (here the Fock space). They are related by\footnote{This
    follows from the relations \eqref{eq:CAR} alone. Since $a(f)^2=0$
    and $\{a(f),a^*(f)\}=\|f\|^2\mathbf 1$, we have
    $(a^*(f)a(f))^2=a^*(f)\{a(f),a^*(f)\}a(f)=\|f\|^2\,a^*(f)a(f)$,
    so for $\|f\|=1$ the occupation number $a^*(f)a(f)$ is a projection,
    with eigenvalues $0$ and $1$. In general, the self-adjoint operator
    $a^*(f)a(f)$ has eigenvalues $0$ and $\|f\|^2$, both of which occur in
    the Fock space, and hence $\|a(f)\|^2=\|a^*(f)a(f)\|=\|f\|^2$.}
\begin{equation}
    \label{eq:a_norm}
    \|a(f)\|=\|a^*(f)\|=\|f\|\;,\qquad f\in\mathfrak h\;.
\end{equation}

In the $c=1$ MQM, where $\mathfrak h=L^2(\mathbb R,d\lambda)$, vectors
$f\in\mathfrak h$ are wave functions $f(\lambda)$, and the operators
above can be written in terms of the fermion field $\Psi(\lambda)$ of
\eqref{eqn:singlethamiltonian} as
\begin{equation}
    \label{eq:smeared_field}
    a(f)=\int d\lambda\,\overline{f(\lambda)}\,\Psi(\lambda)\;,\qquad
    a^*(f)=\int d\lambda\,f(\lambda)\,\Psi^\dagger(\lambda)\;,
    \qquad f\in L^2(\mathbb R,d\lambda)\;.
\end{equation}
These formulas involve an abuse of notation: $\Psi(\lambda)$ at a fixed
point is not an operator on the Fock space but an operator-valued
distribution, formally $a(f)$ with $f$ replaced by the delta function at
$\lambda$, which is not an element of $\mathfrak h$. Only the smeared
fields $a(f)$ and $a^*(f)$ are operators, and \eqref{eq:CAR} is the
smeared version of
$\{\Psi(\lambda),\Psi^\dagger(\lambda')\}=\delta(\lambda-\lambda')$. For
a general $\mathfrak h$ there is no coordinate $\lambda$ and no field
$\Psi(\lambda)$, and we use only $a(f)$ and $a^*(f)$; expressions
containing $\Psi(\lambda)$ always refer to the case
$\mathfrak h=L^2(\mathbb R,d\lambda)$.

The CAR algebra $\CAR(\mathfrak h)$ is the $C^*$-algebra generated by
$\mathbf 1$ and the $a(f)$, $f\in\mathfrak h$, subject to
\eqref{eq:CAR}; in other words, it consists of all polynomials in the
operators $a(f)$ and $a^*(f)$ and their norm limits. This definition
specifies the algebra by the relations \eqref{eq:CAR} alone, without
choosing a representation or a state. The CAR algebra is unique up to isomorphism and simple
\cite{BratteliRobinson2}. If $\dim\mathfrak h=d<\infty$ (e.g.\ $d$
lattice sites or $d$ single-particle levels), then
\begin{equation}
    \CAR(\mathfrak h)=\mathcal B(\Lambda\mathfrak h)\cong M_{2^d}(\mathbb C)\;,
\end{equation}
the algebra of all operators on the $2^d$-dimensional Fock space, and
all its representations are multiples of the Fock representation. For
infinite-dimensional $\mathfrak h$, however, physically different
states, such as the Fock vacuum, the Fermi sea, or a thermal state with
a finite density of fermions, give rise to unitarily inequivalent
representations of $\CAR(\mathfrak h)$ via the GNS construction
(Appendix \ref{App: GNS cons}), and the von Neumann algebras generated in
these representations can be of different types. We therefore work
with the abstract algebra and specify the state separately.

For a self-adjoint one-particle operator $K$ on $\mathfrak h$, its
second quantization $d\Gamma(K)$ is the operator on Fock space acting as
$\sum_{i=1}^nK_i$ on $n$-fermion states, where $K_i$ acts on the $i$-th
fermion; for $\mathfrak h=L^2(\mathbb R,d\lambda)$, in terms of the field, $d\Gamma(K)=\int d\lambda\,\Psi^\dagger K\Psi$. The
Hamiltonian \eqref{eqn:singlethamiltonian} of the double-scaled MQM is
$d\Gamma(h+\smu \mathbf{1})$ with $h=\frac12(p^2-\lambda^2)$, $p=-\rmi\partial_\lambda$, and the number operator is $\hat N\coloneqq d\Gamma(\mathbf 1)$. For a
unitary $u$ on $\mathfrak h$, the second quantization $\Gamma(u)$ acts as
$u\otimes\cdots\otimes u$ on $n$-fermion states, and
$\Gamma(e^{\rmi tK})=e^{\rmi t\,d\Gamma(K)}$. Conjugation by $\Gamma(u)$
maps $a(f)\mapsto a(uf)$. This map makes sense on the abstract algebra:
for every unitary $u$ there is a unique automorphism $\gamma_u$ of
$\CAR(\mathfrak h)$, the Bogoliubov automorphism, with
\begin{equation}
    \gamma_u(a(f))=a(uf)\;,\qquad \gamma_u(a^*(f))=a^*(uf)\;.
\end{equation}
In particular, the time evolution of free fermions is a one-parameter
group of Bogoliubov automorphisms (\cref{sec:cross_1}).\footnote{More
    general Bogoliubov transformations, which mix $a$ and $a^*$, will not be
    needed.}

\subsection{Gauge invariance and the GICAR algebra}

Not all elements of $\CAR(\mathfrak h)$ are physical observables of the
MQM. The singlet sector has a fixed number $N$ of eigenvalues, i.e.\ of
fermions, so physical observables must commute with the fermion number
operator $\hat N$. Equivalently, they must be invariant under the global $\mathrm{U}(1)$ gauge
transformation
\begin{equation}
    \kappa_\vartheta(a(f))=e^{-\rmi\vartheta}a(f)\;,\qquad
    \kappa_\vartheta(a^*(f))=e^{\rmi\vartheta}a^*(f)\;,\qquad
    \vartheta\in\mathbb R/2\pi\mathbb Z\;,
\end{equation}
which is the Bogoliubov automorphism with $u=e^{\rmi\vartheta}\mathbf 1$
and is implemented by conjugation with $e^{\rmi\vartheta\hat N}$.
(This $\mathrm{U}(1)$ is not a subgroup of the $\mathrm{U}(N)$ symmetry of the matrix
model, which has already been used to reduce to the singlet sector.
Rather, the sectors of different fermion number correspond to matrix
models of different sizes $N$, and gauge invariance expresses the fact
that the observables of the MQM of a given size act within a single
sector.) The gauge-invariant CAR algebra is the fixed-point algebra
\begin{equation}
    \GICAR(\mathfrak h)\coloneqq \CAR(\mathfrak h)^{\mathrm{U}(1)}
    =\overline{\operatorname{span}}\left\{a^*(f_1)\cdots a^*(f_n)a(g_n)\cdots a(g_1)\;\middle|\;n\ge0,\ f_i,g_i\in\mathfrak h\right\}\;,
\end{equation}
where $\overline{\operatorname{span}}$ denotes the norm-closed linear
span. This is the algebra of operators that preserve particle number: each normally ordered monomial
annihilates $n$ fermions and creates $n$ fermions. Typical elements
are the one-body operators $a^*(f)a(g)$, which move a single fermion
from the state $g$ to the state $f$. For $\mathfrak h=L^2(\mathbb R,d\lambda)$ and a bounded real function $F(\lambda)$,
consider the smeared density $\int d\lambda\,F(\lambda)\rho(\lambda)=d\Gamma(F)$,
where $\rho$ is the eigenvalue density of \cref{sec:collective}. After a
truncation to finitely many modes, it and its bounded functions belong
to the corresponding finite-dimensional GICAR algebra. Without the
truncation, its bounded Borel functions belong to the weak closure of
$\GICAR(\mathfrak h)$ in the Fock representation.\footnote{Here $\mathfrak h_m$ is a truncation to $m$ single-particle
    levels, see below. The compressions $F_m$ of $F$ to $\mathfrak h_m$ converge strongly to $F$,
    so the unitaries $\Gamma(e^{\rmi tF_m})\in\GICAR(\mathfrak h_m)$ converge
    strongly to $e^{\rmi t\,d\Gamma(F)}$ on Fock space.} Every number-preserving
Bogoliubov automorphism commutes with the gauge action and restricts
to $\GICAR(\mathfrak h)$; in particular, so does the time evolution.

Let $\mathfrak k$ be a Hilbert space of finite dimension
$d$. Since operators that preserve particle number are block diagonal
with respect to $\Lambda\mathfrak k=\bigoplus_j\Lambda^j\mathfrak k$,
\begin{align}
    \GICAR(\mathfrak{k}) = \bigoplus_{j=0}^d \mathcal{B}(\Lambda^j\mathfrak{k})\;,
    \qquad
    \mathcal B(\Lambda^j\mathfrak k)\cong M_{\binom{d}{j}}(\mathbb C)\;.
\end{align}
The summand $j$ is the algebra of all observables of $j$ fermions in $d$
single-particle levels; in particular, the singlet algebra of the
MQM truncated to $d$ single-particle modes is the summand $j=N$ for $N\le d$. The GICAR algebra therefore
contains the $N$-fermion algebras for all $N$ simultaneously.

We now summarize the relation between the matrix quantum mechanics and
the CAR algebra in three steps.

\emph{(i) Singlet sector as $N$ fermions.} A $\mathrm{U}(N)$-invariant wave
function of the matrix $M$ depends only on its eigenvalues. Written
as $\chi(\lambda_1,\dots,\lambda_N)$, it is symmetric under eigenvalue
permutations. Multiplying by the Vandermonde determinant
$\Delta(\lambda)\coloneqq\prod_{i<j}(\lambda_i-\lambda_j)$, which also absorbs the
square root of the Jacobian $\Delta(\lambda)^2$ of the change of variables
$M=\Omega\Lambda\Omega^\dagger$, we obtain a totally antisymmetric wave
function $\tilde\chi\coloneqq\Delta\,\chi$. The radial part of the matrix Laplacian acts on $\chi$ as
$\Delta^{-1}\bigl(\sum_i\partial_{\lambda_i}^2\bigr)\Delta$, so after conjugation
by $\Delta$ it becomes the ordinary Laplacian $\sum_i\partial_{\lambda_i}^2$. Hence the
singlet Hamiltonian becomes the free fermion Hamiltonian
\eqref{eqn:singhamiltonianMQM}, the singlet Hilbert space is
$\Lambda^N\mathfrak h$ with $\mathfrak h=L^2(\mathbb R,d\lambda)$, and the
algebra of singlet observables is
$\mathscr A_N\coloneqq \mathcal B(\Lambda^N\mathfrak h)$, a type I$_\infty$ factor (or a
matrix algebra after truncation to finitely many single-particle levels).

\emph{(ii) Second quantization and the CAR algebra.} Collecting the
sectors with different numbers of fermions into the Fock space
$\mathcal F_-(\mathfrak h)=\bigoplus_N\Lambda^N\mathfrak h$, we introduce the
fermion field $\Psi(\lambda)$ and its smeared versions $a(f)$, which
generate $\CAR(\mathfrak h)$. The sector with $N$ fermions describes the
MQM of an $N\times N$ matrix, and the Hamiltonian of the double-scaled
MQM is $d\Gamma(h+\smu\mathbf 1)$.

\emph{(iii) Singlet observables from the $N$-fermion representation of
    GICAR.} The operators in the CAR algebra that preserve fermion number form
$\GICAR(\mathfrak h)$, whose $N$-fermion block is weakly dense in the
singlet algebra $\mathcal B(\Lambda^N\mathfrak h)$ of the MQM of size $N$.
For a function $o(\lambda,p)$ on the phase space of a single
eigenvalue, the single-trace operator $\Tr\,o(M,P)$, where $P$ is the
momentum conjugate to $M$, acts on singlets as the one-body operator
$d\Gamma(o)=\sum_{i=1}^No(\lambda_i,p_i)$ with
$p_i\coloneqq-\rmi\partial_{\lambda_i}$, up to ordering ambiguities.
Products of creation and annihilation operators with equal numbers
span a norm-dense subalgebra of the gauge-invariant algebra, as summarized in
\cref{tbl:MQM_CAR}. Since $\GICAR(\mathfrak h)$ acts on all fermion-number sectors
$N$ simultaneously, the large-$N$ limit can be taken within a single
algebra; this is done in \cref{lem:largeN} below, by taking the
normalized trace on the $N$-fermion block of a truncation to $m$
single-particle levels, with $N/m\to\nu$.

\begin{table}[htbp]
    \caption{Dictionary between the singlet sector of the matrix quantum
        mechanics and the free fermion description. The identification of
        $\Tr\,o(M,P)$ with $d\Gamma(o)$ holds on singlets up to ordering
        ambiguities of $M$ and $P$.}
    \label{tbl:MQM_CAR}
    \begin{center}
        \small
        \begin{tabular}{c|c}
            \hline
            Matrix quantum mechanics (singlet sector)               & Free fermions                                                                     \\
            \hline\hline
            $\mathrm{U}(N)$-invariant wave function $\chi(\lambda)$ & antisymmetric wave function $\Delta(\lambda)\chi(\lambda)\in\Lambda^N\mathfrak h$ \\
            \hline
            matrix size $N$                                         & fermion number $N$                                                                \\
            \hline
            $\Tr\,o(M,P)$                                           & one-body operator $d\Gamma(o)=\sum_{i=1}^N o(\lambda_i,p_i)$                      \\
            \hline
            $\Tr\,\delta(\lambda-M)$                                & collective field $\rho(\lambda)=\Psi^\dagger(\lambda)\Psi(\lambda)$               \\
            \hline
            finite-mode singlet generators          & products $a^*(f_1)\cdots a^*(f_n)a(g_n)\cdots a(g_1)$                             \\
            \hline
            full singlet observable algebra                         & \shortstack{$\mathcal B(\Lambda^N\mathfrak h)$, weak closure of GICAR\\in the $N$-fermion representation} \\
            \hline
            Hamiltonian of the double-scaled MQM                    & $d\Gamma(h+\smu\mathbf 1)$, $h=\frac12(p^2-\lambda^2)$                                     \\
            \hline
        \end{tabular}
    \end{center}
\end{table}

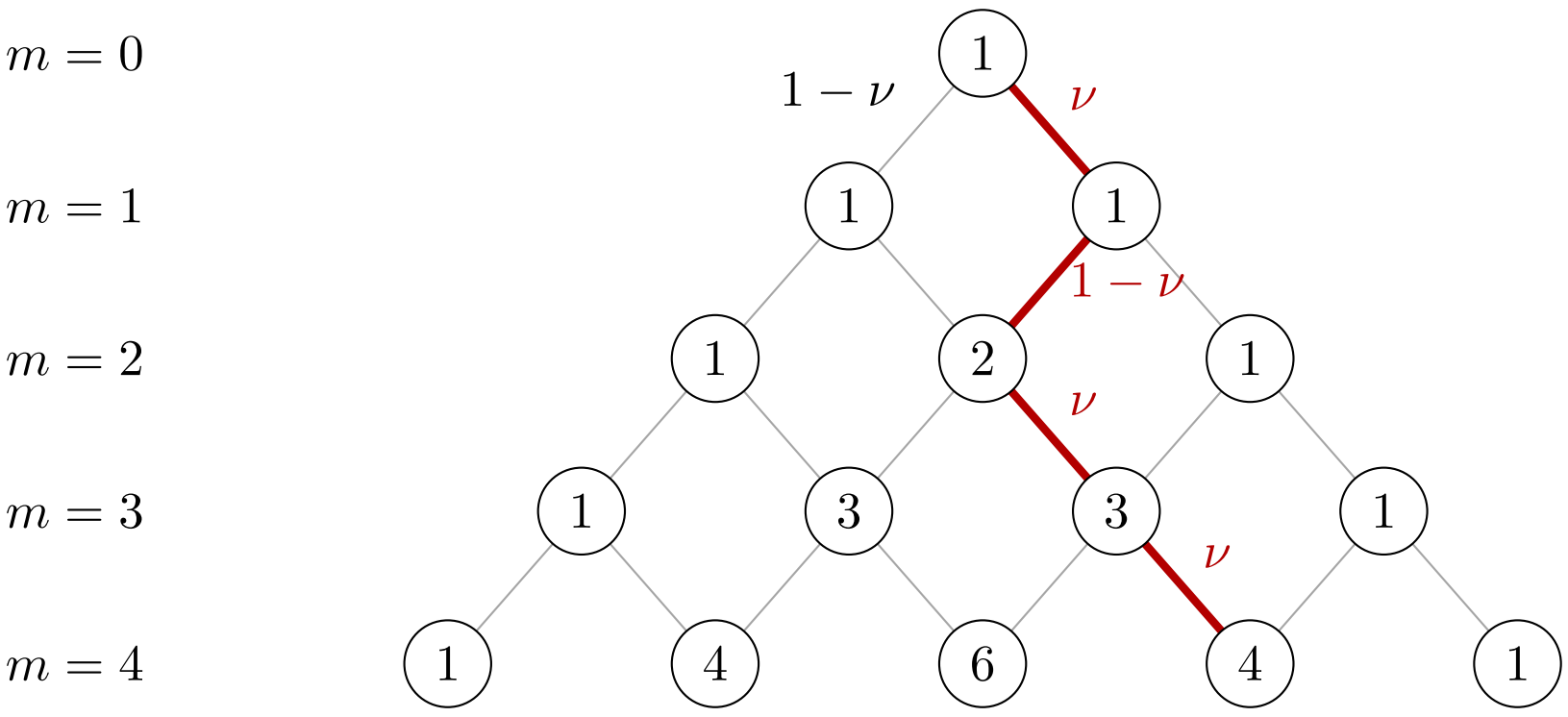
\begin{figure}[htbp]
    \centering
    \begin{tikzpicture}[x=1.15cm,y=1.05cm]
        \foreach \m in {0,...,4} {
                \node[left,font=\small] at (-4.9,-\m) {$m=\m$};
                \foreach \j in {0,...,\m} {
                        \pgfmathtruncatemacro{\b}{round(factorial(\m)/(factorial(\j)*factorial(\m-\j)))}
                        \coordinate (n\m-\j) at ({(\j-\m/2)*1.6},-\m);
                    }
            }
        \foreach \m in {0,...,3} {
                \pgfmathtruncatemacro{\mm}{\m+1}
                \foreach \j in {0,...,\m} {
                        \pgfmathtruncatemacro{\jj}{\j+1}
                        \draw[gray!70] (n\m-\j) -- (n\mm-\j);
                        \draw[gray!70] (n\m-\j) -- (n\mm-\jj);
                    }
            }
        \draw[line width=1.6pt,red!70!black] (n0-0) -- (n1-1) -- (n2-1) -- (n3-2) -- (n4-3);
        \node[red!70!black,font=\small,above right] at ($(n0-0)!0.5!(n1-1)$) {$\nu$};
        \node[red!70!black,font=\small,right] at ($(n1-1)!0.5!(n2-1)$) {$1-\nu$};
        \node[red!70!black,font=\small,above right] at ($(n2-1)!0.5!(n3-2)$) {$\nu$};
        \node[red!70!black,font=\small,above right] at ($(n3-2)!0.5!(n4-3)$) {$\nu$};
        \node[font=\small,above left] at ($(n0-0)!0.5!(n1-0)$) {$1-\nu$};
        \foreach \m in {0,...,4} {
                \foreach \j in {0,...,\m} {
                        \pgfmathtruncatemacro{\b}{round(factorial(\m)/(factorial(\j)*factorial(\m-\j)))}
                        \node[circle,draw,fill=white,inner sep=1.5pt,minimum size=17pt,font=\small] at (n\m-\j) {\b};
                    }
            }
    \end{tikzpicture}

    \caption{Bratteli diagram of the algebras $\GICAR(\mathfrak h_m)$,
        $m=0,\dots,4$. The node in row $m$ and position $j=0,\dots,m$ from
        the left is the $j$-fermion block
        $\mathcal B(\Lambda^j\mathfrak h_m)\cong M_{\binom mj}(\mathbb C)$,
        labeled by its size $\binom mj$. When a level is added, the
        $j$-fermion block embeds into the $j$-fermion block if the new level
        is empty (down-left) and into the $(j+1)$-fermion block if it is
        occupied (down-right). The trace $\tau_\nu$ assigns the weights
        $1-\nu$ and $\nu$ to these edges, so that a path from the top, i.e.\
        an occupation pattern of the first $m$ levels, has weight
        $\nu^j(1-\nu)^{m-j}$ (\cref{lem:largeN}). The highlighted path has
        weight $\nu^3(1-\nu)$.}
    \label{fig:bratteli}
\end{figure}

Let us return to the case where $\mathfrak h$ is an infinite-dimensional
separable Hilbert space, and choose an increasing sequence of finite-dimensional
subspaces $\mathfrak{h}_1\subset\mathfrak{h}_2\subset\cdots$ with
$\dim\mathfrak h_m=m$ and dense union (e.g.\ the span of the first $m$
vectors of an orthonormal basis, i.e.\ a truncation to $m$
single-particle levels). The canonical unital embeddings
$\CAR(\mathfrak h_m)\subset\CAR(\mathfrak h_{m+1})$ restrict to
embeddings of the GICAR algebras, and
\begin{align}\label{eq:A_GICAR}
    \mathcal{A}
    \coloneqq
    \GICAR(\mathfrak h)
    =
    \overline{\bigcup_m \GICAR(\mathfrak{h}_m)}^{\,\|\cdot\|}\;,
\end{align}
which does not depend on the choice of the sequence. (We use the
calligraphic letter $\mathcal A$ for this $C^*$-algebra, and script
letters for von Neumann algebras.) The diagram recording these
embeddings (the Bratteli diagram) is Pascal's triangle: under $\mathfrak h_m\subset\mathfrak
    h_{m+1}$, the $j$-fermion block of $\GICAR(\mathfrak h_m)$ embeds into the
$j$- and $(j+1)$-fermion blocks of $\GICAR(\mathfrak h_{m+1})$, depending
on whether the new level is empty or occupied (\cref{fig:bratteli}). For a finite-dimensional
subspace $\mathfrak a\subset\mathfrak h$ we write $A=\bigoplus_{j}A_j$
for the decomposition of $A\in\GICAR(\mathfrak a)\subset\mathcal A$.

The states of free fermions that will appear below are quasi-free,
meaning that all correlation functions are determined by the two-point
function via Wick's theorem. For an operator $0\le T\le\mathbf 1$ on
$\mathfrak h$ (the one-particle density operator), the gauge-invariant
quasi-free state $\omega_T$ on $\CAR(\mathfrak h)$ is defined by
\begin{equation}
    \label{eq:quasifree_def}
    \omega_T\bigl(a^*(f_n)\cdots a^*(f_1)a(g_1)\cdots a(g_m)\bigr)=\delta_{nm}\det\bigl[(g_i,Tf_j)\bigr]_{i,j=1}^n\;.
\end{equation}
In particular $\omega_T(a^*(f)a(g))=(g,Tf)$, so $T$ determines the occupation
probabilities of single-particle states. For instance, the Fermi sea of
\cref{sec:c1} is described, in a one-sided realization, by $\omega_T$
with $T$ the projection onto single-particle states with energy below
$-\smu$; it is a pure state, and its GNS
representation is irreducible (type I). A thermal state of free
fermions with inverse temperature $\sbeta$ corresponds to the Fermi--Dirac distribution $T=(1+e^{\sbeta(h+\smu)})^{-1}$.
Since $\omega_T\circ\gamma_u=\omega_{u^*Tu}$, the state $\omega_T$ is
invariant under all Bogoliubov automorphisms if $T$ is a multiple of
the identity.

\subsection{Fixed-density tracial state}

At finite $m$ and $N$, a natural choice of state on the $N$-fermion algebra
$\mathcal B(\Lambda^N\mathfrak h_m)$ that is independent of the
dynamics is the normalized trace. This is the maximally mixed state
at fixed fermion number. The following lemma describes its large-$N$
limit.

\begin{lemma}\label{lem:largeN}
    Let $\mathfrak a\subset\bigcup_m\mathfrak h_m$ be finite-dimensional with $\dim
        \mathfrak a=d$, and $A=\bigoplus_{j=0}^dA_j\in\GICAR(\mathfrak a)$. For
    $\mathfrak a\subset\mathfrak h_m$ and $0\le N\le m$, let
    $\tr_{m,N}\coloneqq\binom{m}{N}^{-1}\Tr_{\Lambda^N\mathfrak h_m}$ be the
    normalized trace on the $N$-fermion sector. Then
    \begin{equation}
        \label{eq:trace_before_limit}
        \tr_{m,N}(A)=\sum_{j=0}^{d}\frac{\binom{m-d}{N-j}}{\binom{m}{N}}\Tr_{\Lambda^j\mathfrak a}(A_j)\;,
    \end{equation}
    where binomial coefficients outside their usual range are understood to vanish.
    In the limit $m,N\to\infty$ with $N/m\to\nu\in[0,1]$,
    \begin{equation}
        \label{eq:trace_after_limit}
        \lim \tr_{m,N}(A)=\tau_\nu(A)\coloneqq \sum_{j=0}^{d}\nu^j(1-\nu)^{d-j}\Tr_{\Lambda^j\mathfrak a}(A_j)\;.
    \end{equation}
\end{lemma}

\begin{proof}
    Using $\Lambda^N(\mathfrak a\oplus\mathfrak b)=\bigoplus_j\Lambda^j\mathfrak a\otimes\Lambda^{N-j}\mathfrak b$
    with $\mathfrak b\coloneqq\mathfrak h_m\ominus\mathfrak a$ the
    orthogonal complement of $\mathfrak a$ in $\mathfrak h_m$, we see that $A$
    acts on the $N$-fermion sector as
    $\bigoplus_jA_j\otimes\mathbf 1_{\Lambda^{N-j}\mathfrak b}$, which gives
    \eqref{eq:trace_before_limit}. For fixed $d$ and $j$,
    \begin{equation}
        \frac{\binom{m-d}{N-j}}{\binom{m}{N}}
        =\frac{\prod_{i=0}^{j-1}(N-i)\,\prod_{i=0}^{d-j-1}(m-N-i)}{\prod_{i=0}^{d-1}(m-i)}
        \longrightarrow \nu^j(1-\nu)^{d-j}\,. \qedhere
    \end{equation}
\end{proof}

When all configurations of $N$ fermions in $m$ modes are equally
likely, the weight in \eqref{eq:trace_before_limit} is the probability
of a specified occupation pattern with $j$ occupied modes in $\mathfrak a$.
The number of occupied modes in $\mathfrak a$ has a hypergeometric
distribution. In the limit \eqref{eq:trace_after_limit}, each mode
is occupied independently with probability $\nu$, so this distribution
becomes binomial. We call $\nu=\lim N/m$ the filling fraction and
assume $0<\nu<1$ throughout the rest of the paper unless otherwise stated.

\begin{lemma}\label{lem:quasifree}
    The functionals \eqref{eq:trace_after_limit} define a tracial state
    $\tau_\nu$ on $\mathcal A$. On each $\GICAR(\mathfrak a)$ it is faithful
    and given by
    \begin{equation}
        \label{eq:density}
        \tau_\nu(A)=\Tr_{\Lambda\mathfrak a}(\rho_{\nu,\mathfrak a}A)\;,
        \qquad
        \rho_{\nu,\mathfrak a}\coloneqq\nu^{\hat N_{\mathfrak a}}(1-\nu)^{d-\hat N_{\mathfrak a}}
        =\bigotimes_{k=1}^{d}\begin{pmatrix}1-\nu&0\\0&\nu\end{pmatrix}\;,
    \end{equation}
    where $\hat N_{\mathfrak a}$ is the number operator on $\Lambda\mathfrak a$.
    Moreover, $\tau_\nu$ is the restriction to $\mathcal A$ of the
    gauge-invariant quasi-free state $\omega_\nu$ on $\CAR(\mathfrak h)$
    with two-point function
    \begin{equation}
        \label{eq:two_point}
        \omega_\nu\bigl(a^*(f)a(g)\bigr)=\nu\,(g,f)\;,
    \end{equation}
    and is invariant under all Bogoliubov automorphisms
    $\gamma_u:a(f)\mapsto a(uf)$ with $u$ unitary on $\mathfrak h$:
    $\tau_\nu\circ\gamma_u=\tau_\nu$.
\end{lemma}

\begin{proof}
    The equality \eqref{eq:density} is immediate from
    \eqref{eq:trace_after_limit}. Since $\rho_{\nu,\mathfrak a}$ is a function
    of $\hat N_{\mathfrak a}$, which is central in $\GICAR(\mathfrak a)$,
    $\tau_\nu$ is tracial on $\GICAR(\mathfrak a)$; since all eigenvalues of
    $\rho_{\nu,\mathfrak a}$ are positive, it is faithful. The product form of
    $\rho_{\nu,\mathfrak a}$ shows that the functionals for $\mathfrak a\subset
        \mathfrak a'$ are compatible, so they define a tracial state on the
    union, which extends by continuity to $\mathcal A$. The density matrix
    $\rho_{\nu,\mathfrak a}$ is the Gibbs state $e^{-\sbeta
                \hat N_{\mathfrak a}}/Z$ with $e^{-\sbeta}=\nu/(1-\nu)$ and
    partition function $Z$. This density matrix defines the
    quasi-free state with two-point function \eqref{eq:two_point}
    \cite{BratteliRobinson2}. A gauge-invariant quasi-free state is
    determined by its two-point function, and \eqref{eq:two_point} is
    invariant under $f\mapsto uf$, $g\mapsto ug$.
\end{proof}

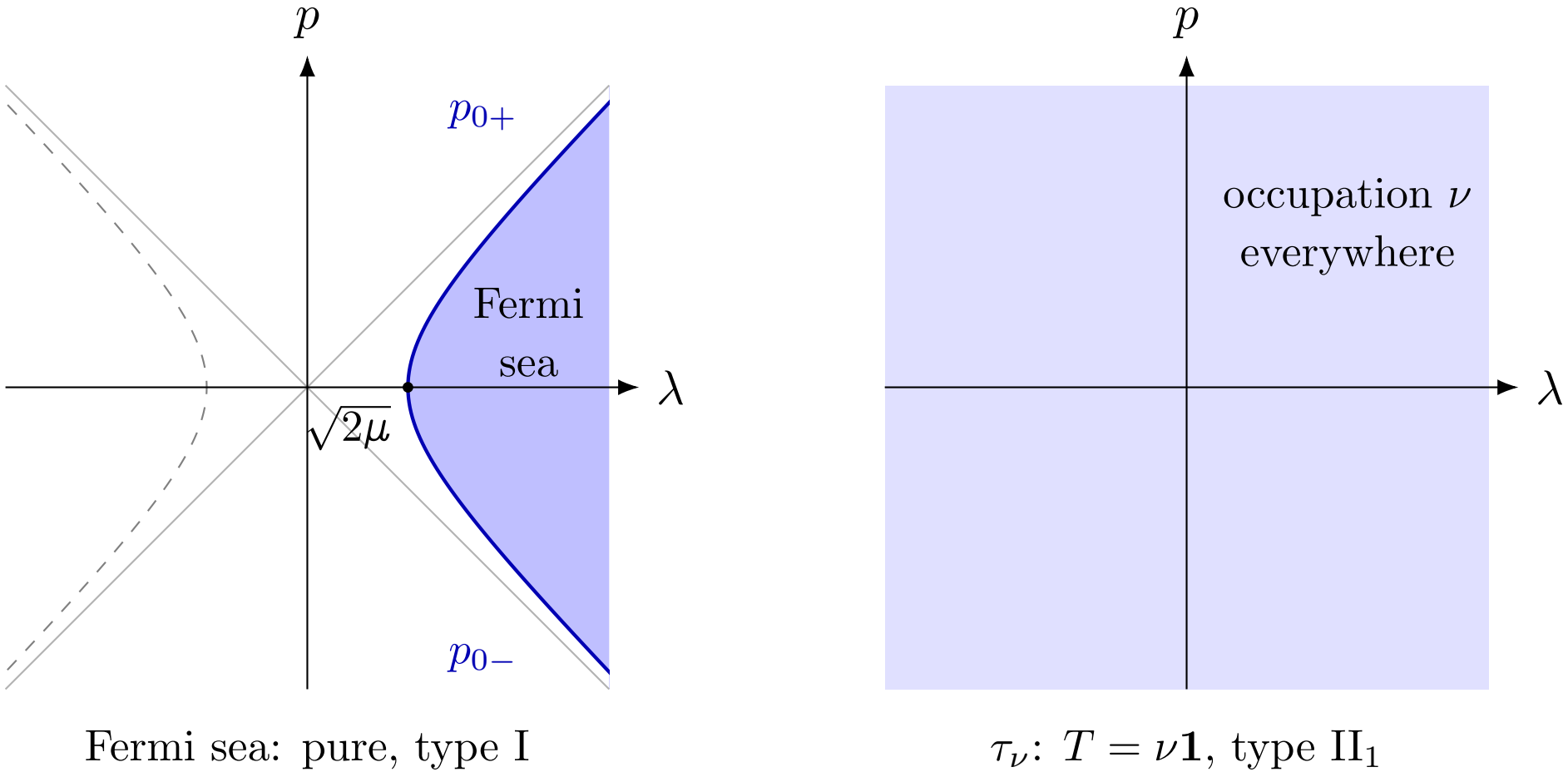
\begin{figure}[htbp]
    \centering
    \begin{tikzpicture}[scale=0.8,>=Latex]
        \begin{scope}
            \clip (-3,-3) rectangle (3,3);
            \fill[blue!25] plot[domain=-3:3,smooth,samples=60] ({sqrt(\x*\x+1)},\x) -- (3,3) -- (3,-3) -- cycle;
            \draw[thick,blue!70!black] plot[domain=-3:3,smooth,samples=60] ({sqrt(\x*\x+1)},\x);
            \draw[dashed,gray] plot[domain=-3:3,smooth,samples=60] ({-sqrt(\x*\x+1)},\x);
            \draw[gray!60] (-3,-3) -- (3,3);
            \draw[gray!60] (-3,3) -- (3,-3);
        \end{scope}
        \draw[->] (-3,0) -- (3.3,0) node[right] {$\lambda$};
        \draw[->] (0,-3) -- (0,3.3) node[above] {$p$};
        \fill (1,0) circle (1.5pt) node[below left,font=\small] {$\sqrt{2\smu}$};
        \node[font=\small,align=center] at (2.2,0.55) {Fermi\\ sea};
        \node[font=\small,blue!70!black] at (1.75,2.7) {$p_{0+}$};
        \node[font=\small,blue!70!black] at (1.75,-2.7) {$p_{0-}$};
        \node[font=\small] at (0,-3.6) {Fermi sea: pure, type I};
    \end{tikzpicture}
    \hspace{1.2cm}
    \begin{tikzpicture}[scale=0.8,>=Latex]
        \fill[blue!12] (-3,-3) rectangle (3,3);
        \draw[->] (-3,0) -- (3.3,0) node[right] {$\lambda$};
        \draw[->] (0,-3) -- (0,3.3) node[above] {$p$};
        \node[font=\small,align=center,fill=blue!12] at (1.6,1.6) {occupation $\nu$\\ everywhere};
        \node[font=\small] at (0,-3.6) {$\tau_\nu$: $T=\nu\mathbf 1$, type II$_1$};
    \end{tikzpicture}
    \caption{Phase space $(\lambda,p)$ of a single eigenvalue. Left: the
        Fermi sea of the double-scaled MQM fills the region $h<-\smu$ to the
        right of the hyperbola $\frac12(p^2-\lambda^2)=-\smu$, whose upper and lower edges on the right-hand side are
        $p_{0\pm}$ (\cref{sec:collective}). It
        is a pure state, and its GNS representation is of type I. Right: the
        tracial state $\tau_\nu$ is the restriction of the quasi-free state with $T=\nu\mathbf 1$,
        in which every single-particle state is occupied with probability
        $\nu$, independently of the Hamiltonian. On the GICAR algebra it
        generates the type II$_1$ factor $\mathscr R_\nu$. The Fermi--Dirac
        states discussed in \cref{sec:discussion} interpolate between the
        two choices of one-particle density in a one-sided realization (left: zero temperature, $\sbeta\to\infty$; right: infinite
        temperature, $\sbeta\to0$ at fixed filling fraction $\nu$).}
    \label{fig:phase}
\end{figure}

Explicitly, the normally ordered $2n$-point functions of $\tau_\nu$ are
\begin{equation}
    \label{eq:npoint}
    \tau_\nu\bigl(a^*(f_n)\cdots a^*(f_1)a(g_1)\cdots a(g_n)\bigr)=\nu^n\det\bigl[(g_i,f_j)\bigr]_{i,j=1}^n\;.
\end{equation}
Since $\tau_\nu$ is invariant under all unitaries of $\mathfrak h$, it
is independent of the dynamics and of the choice of single-particle
basis; in particular, it carries no information about the Fermi sea
(\cref{fig:phase}). The inverted harmonic oscillator (IHO) enters our
construction only through the automorphisms discussed in the following
sections.

\begin{remark}
    On the full CAR algebra, $\omega_\nu$ is the Kubo--Martin--Schwinger (KMS) state at inverse
    temperature $\sbeta$ for the dynamics generated by the number operator,
    $e^{-\sbeta}=\nu/(1-\nu)$. Its modular group is the gauge action
    $a(f)\mapsto e^{-\rmi s\sbeta}a(f)$ (up to orientation), and its GNS von
    Neumann algebra is the Powers factor, a hyperfinite factor of type
    III$_\lambda$, with
    $\lambda=\min\{\nu/(1-\nu),(1-\nu)/\nu\}$ for $\nu\neq 1/2$, and the
    hyperfinite type II$_1$ factor for $\nu=1/2$ \cite{Powers:1967}. Since
    this modular flow acts trivially on gauge-invariant observables,
    $\tau_\nu$ is a trace on $\mathcal A$ for every $\nu$. For
    $\nu=1/2$, $\omega_\nu$ is itself a trace on the CAR algebra, which
    gives the standard construction of the hyperfinite type II$_1$ factor
    (see, for example, \cite{Chandrasekaran:2022cip}); the algebra
    $\mathscr R_\nu$ constructed below is then its gauge-invariant
    subalgebra.
\end{remark}

Let $(\mathscr H_\nu,\pi_\nu,\Omega_\nu)$ be the GNS representation of
$\tau_\nu$ (Appendix \ref{App: GNS cons}), and define
\begin{equation}
    \mathscr R_\nu\coloneqq \pi_\nu(\mathcal A)''\;.
\end{equation}
Since $\tau_\nu$ is faithful on each $\GICAR(\mathfrak h_m)$, $\pi_\nu$
is injective on these finite-dimensional algebras, and we identify
$\GICAR(\mathfrak a)$ with its image. The state extends to a faithful
normal tracial state on $\mathscr R_\nu$,
$\tau_\nu(X)=\langle\Omega_\nu,X\Omega_\nu\rangle$, and we write
$\normtwo{X}\coloneqq\tau_\nu(X^*X)^{1/2}=\|X\Omega_\nu\|$ for the
2-norm, i.e.\ the norm of the vector $X\Omega_\nu$ in $\mathscr H_\nu$.
Faithfulness of $\tau_\nu$ on $\mathscr R_\nu$ follows because the right
multiplications $\pi_\nu(A)\Omega_\nu\mapsto\pi_\nu(AB)\Omega_\nu$,
$B\in\mathcal A$, are bounded by $\|B\|$, since
$\tau_\nu(B^*A^*AB)=\tau_\nu(ABB^*A^*)\le\|B\|^2\tau_\nu(A^*A)$. They
commute with $\mathscr R_\nu$ and map $\Omega_\nu$ to a dense subset, so
that $\Omega_\nu$ is separating.

\subsection{\texorpdfstring{$\mathscr R_\nu$}{R} is the hyperfinite type II\texorpdfstring{$_1$}{1} factor}

We will use the statistical independence of disjoint
sets of modes:
\begin{equation}\label{eq:independence}
    \tau_\nu(AB)=\tau_\nu(A)\tau_\nu(B)\;,
    \qquad A\in\GICAR(\mathfrak a)\;,\quad B\in\GICAR(\mathfrak b)\;,\quad \mathfrak a\perp\mathfrak b\;.
\end{equation}
This holds because $A$ and $B$ are even: in the occupation-number basis, with
modes ordered by blocks, they act on separate tensor factors of the
product density matrix \eqref{eq:density}.

\begin{proposition}\label{prop:II1}
    For every $\nu\in(0,1)$, $\mathscr R_\nu$ is the hyperfinite type II$_1$
    factor.
\end{proposition}

\begin{proof}
    We first show that $\mathscr R_\nu$ is a factor. Let $Z=Z^*$ be in the
    center of $\mathscr R_\nu$, and let $\varepsilon>0$. By Kaplansky's density theorem
    \cite{Kaplansky:1951}, the union of the local algebras
    $\GICAR(\mathfrak a)$ is dense in $\mathscr R_\nu$ with respect to
    $\normtwo{\cdot}$, so there is a
    finite-dimensional $\mathfrak a$ and a self-adjoint
    $A\in\GICAR(\mathfrak a)$ with $\normtwo{Z-A}<\varepsilon$. Choose
    $\mathfrak b\perp\mathfrak a$ with $\dim\mathfrak b=\dim\mathfrak a$
    and a unitary $u$ on $\mathfrak a\oplus\mathfrak b$ exchanging
    orthonormal bases of $\mathfrak a$ and $\mathfrak b$. Its second
    quantization $U\coloneqq\Gamma(u)$ preserves particle number, so
    $U\in\GICAR(\mathfrak a\oplus\mathfrak b)\subset\mathscr R_\nu$, and
    $A'\coloneqq UAU^*\in\GICAR(\mathfrak b)$ is a copy of $A$. Centrality gives
    $UZU^*=Z$, and unitary invariance of $\normtwo{\cdot}$ (a consequence of
    the trace property) gives
    \begin{equation}
        \normtwo{Z-A'}=\normtwo{U(Z-A)U^*}=\normtwo{Z-A}<\varepsilon\;.
    \end{equation}
    The two copies have the same mean and variance, and by
    \eqref{eq:independence} $\tau_\nu(AA')=\tau_\nu(A)^2$. Hence
    \begin{equation}\label{eq:variance}
        2\operatorname{Var}_{\tau_\nu}(A)
        =2\bigl[\tau_\nu(A^2)-\tau_\nu(A)^2\bigr]
        =\bigl(\normtwo{A-A'}\bigr)^2
        \leq\bigl(\normtwo{A-Z}+\normtwo{Z-A'}\bigr)^2
        <4\varepsilon^2\;.
    \end{equation}
    As $\varepsilon\to0$, the mean and the variance of $A$ converge to
    those of $Z$, since $|\tau_\nu(A)-\tau_\nu(Z)|\le\normtwo{A-Z}$ and
    $|\normtwo{A}-\normtwo{Z}|\le\normtwo{A-Z}$, so
    $\bigl(\normtwo{Z-\tau_\nu(Z)\mathbf 1}\bigr)^2=\operatorname{Var}_{\tau_\nu}(Z)=0$,
    and faithfulness of $\tau_\nu$ gives $Z=\tau_\nu(Z)\mathbf 1$. Applying this to the
    real and imaginary parts of a central element shows that
    $\mathscr R_\nu$ is a factor.

    Next, $\tau_\nu$ is a faithful normal tracial state with
    $\tau_\nu(\mathbf 1)=1$, so $\mathscr R_\nu$ is a finite factor, i.e.\
    of type I$_n$ or II$_1$. It contains the algebras
    $\GICAR(\mathfrak h_m)$, which contain matrix algebras
    $M_{\binom{m}{\lfloor m/2\rfloor}}(\mathbb C)$ of unbounded size, so
    $\mathscr R_\nu$ is infinite-dimensional and hence of type II$_1$.
    Finally, $\mathscr R_\nu$ is generated by an increasing sequence of
    finite-dimensional algebras, so it is hyperfinite. By the uniqueness of
    the hyperfinite II$_1$ factor \cite{MurrayvonNeumann:1943}, all
    $\mathscr R_\nu$ are isomorphic.
\end{proof}

\cref{prop:II1} is essentially known: the GICAR algebra is the
approximately finite-dimensional (AF) algebra of Pascal's triangle, whose extremal traces are classified
\cite{VershikKerov:1987}. The states $\tau_\nu$ are extremal, and a
tracial state is extremal if and only if its GNS von Neumann algebra is
a factor \cite{dixmier1969c}; this gives the factoriality of
$\mathscr R_\nu$. We have included a self-contained proof in order to
make the paper accessible to physicists, and because the statistical
independence \eqref{eq:independence} will also be used below. The argument above is a noncommutative version of the Hewitt--Savage
zero-one law \cite{HewittSavage:1955}: a central element is invariant
under finite permutations of modes, while the state is a product state.
In fact, the extremal traces of $\mathcal A$ are exactly the states
$\tau_\nu$, $\nu\in[0,1]$, a noncommutative version of de Finetti's
theorem \cite{VershikKerov:1987}. Physically, the filling fraction $\nu$
is a macroscopic classical observable \cite{van2026global}, and fixing it
selects a single superselection sector.

\begin{remark}
    The state $\tau_\nu$ is the large-$N$ limit of the maximum-entropy
    state at fixed fermion number, not of the ground state. The ground
    state of the double-scaled MQM is the Fermi sea, a pure quasi-free
    state, whose GNS representation is of type I. The situation is
    analogous to the static patch of de Sitter space, where the
    maximum-entropy state gives rise to a type II$_1$ algebra
    \cite{Chandrasekaran:2022cip}.
\end{remark}

\section{First crossed product: time evolution}
\label{sec:cross_1}

Thus far, $\mathscr R_\nu$ has been constructed purely kinematically. We now introduce
dynamics, generated by a self-adjoint one-particle Hamiltonian $h$ on
$\mathfrak h$. Throughout this section we assume that the spectrum
$\sigma(h)$ of $h$ is purely absolutely continuous and that the
set of differences of spectral values is dense in $\mathbb R$,
\begin{equation}
    \label{eq:spec_diff}
    \overline{\{E_1-E_2\mid E_1,E_2\in\sigma(h)\}}=\mathbb R\;.
\end{equation}
Both conditions hold for the IHO, which
describes the double-scaled $c=1$ MQM, and for the free particle. The
stronger property that the spectrum is scale-free (\cref{ass:h}) will be
needed only in \cref{sec:cross_2}. By contrast, the harmonic oscillator
has a discrete spectrum, and its time evolution is almost periodic.

Adding a constant to $h$, such as the shift $\smu$ in
\eqref{eqn:singlethamiltonian} or a chemical potential, does not affect
our results. Indeed, replacing $h$ by $h+c\mathbf 1$, $c\in\mathbb R$,
multiplies $e^{\rmi th}$ by the phase $e^{\rmi tc}$, i.e.\ composes the
time evolution with a gauge transformation, which acts trivially on
$\mathcal A$. The assumptions above are also invariant under this shift.
The chemical potential does matter for the choice of state, e.g.\ for the
Fermi sea or a thermal state, but the tracial state $\tau_\nu$ does not
depend on it.

\subsection{Time evolution as a \texorpdfstring{$W^*$}{W*}-dynamical system}

The Heisenberg time evolution generated by the second quantization
$d\Gamma(h)$ (\cref{sec:CAR}) acts on the creation and annihilation
operators by
\begin{equation}
    \label{eq:alpha}
    \alpha_t(a(f)) = a(u_tf)\;, \qquad \alpha_t(a^*(f)) = a^*(u_tf)\;, \qquad u_t\coloneqq e^{\rmi th}\;,
\end{equation}
i.e.\ as the one-parameter group of Bogoliubov automorphisms
$\alpha_t=\gamma_{u_t}$. It commutes
with the gauge action and hence restricts to $\mathcal A$. By
\cref{lem:quasifree}, $\tau_\nu\circ\alpha_t=\tau_\nu$, so $\alpha_t$ is
implemented in the GNS representation by the unitaries
$U_t\pi_\nu(A)\Omega_\nu=\pi_\nu(\alpha_t(A))\Omega_\nu$, and extends to a
normal automorphism of $\mathscr R_\nu$. Since $t\mapsto u_t$ is
strongly continuous and $\|a(f)\|=\|f\|$ by \eqref{eq:a_norm}, the action on
$\mathcal A$ is point-norm continuous. The implementing unitaries are
therefore strongly continuous, and the extended action is
point-ultraweakly continuous. We thus obtain a $W^*$-dynamical system
(Appendix \ref{App: Wstar-dyn})
\begin{equation}
    (\mathscr{R}_\nu,\mathbb{R},\alpha)\;.
\end{equation}

The Fock-space expression $d\Gamma(h)$ does not directly define an
observable Hamiltonian in the GNS representation of $\tau_\nu$. As we
will see, the time evolution is outer, and the generator of the
unitaries $U_t$ is not affiliated with $\mathscr R_\nu$.

Since the spectrum of $h$ is purely absolutely continuous, the matrix
elements $(f,u_tg)$ decay as $t\to\pm\infty$. This gives the following
lemma, from which we derive the ergodicity and outerness of $\alpha$
(\cref{cor:ergodic}).

\begin{lemma}[Mixing]\label{lem:mixing}
    Let the spectrum of $h$ be purely absolutely continuous. Then, for all $X,Y\in\mathscr R_\nu$,
    \begin{equation}
        \lim_{t\to\pm\infty}\tau_\nu\bigl(X\alpha_t(Y)\bigr)=\tau_\nu(X)\tau_\nu(Y)\;.
    \end{equation}
\end{lemma}

\begin{proof}
    First let $X,Y\in\mathcal A$ be gauge-invariant monomials in creation and
    annihilation operators. Since $\omega_\nu$ is quasi-free, $\tau_\nu(X\alpha_t(Y))$
    is a finite sum over pairings of the creation and annihilation
    operators of $X$ and $\alpha_t(Y)$, each weighted by a sign and a
    product of the contractions $\omega_\nu(a^*(f)a(g))=\nu\,(g,f)$ and
    $\omega_\nu(a(g)a^*(f))=(1-\nu)\,(g,f)$. The pairings that
    do not connect $X$ with $\alpha_t(Y)$ sum up to
    $\tau_\nu(X)\tau_\nu(\alpha_t(Y))=\tau_\nu(X)\tau_\nu(Y)$; since $X$ and $Y$
    are even, the signs factorize. Each remaining pairing contains at least
    one factor of the form $(f,u_tg)$ or $(u_tg,f)$. Let $\mu_{f,g}$ be
    the spectral measure of $h$ for the pair $f,g$, defined by
    $(f,F(h)g)=\int F(E)\,d\mu_{f,g}(E)$ for bounded functions $F$. Since the
    spectrum of $h$ is purely absolutely continuous, $\mu_{f,g}$ is absolutely
    continuous with respect to the Lebesgue measure for all
    $f,g\in\mathfrak h$, i.e.\ $d\mu_{f,g}(E)=\rho_{f,g}(E)\,dE$ with
    $\rho_{f,g}\in L^1(\mathbb R)$. Hence
    $(f,u_tg)=\int e^{\rmi tE}\rho_{f,g}(E)\,dE\to 0$ as $t\to\pm\infty$ by the
    Riemann--Lebesgue lemma. This proves the claim for monomials, and by
    linearity for the $*$-algebra they span.

    For general $X,Y\in\mathscr R_\nu$ and $\varepsilon>0$, choose by
    Kaplansky's density theorem \cite{Kaplansky:1951} $X',Y'$ in this
    $*$-algebra with $\|X'\|\le\|X\|$, $\|Y'\|\le\|Y\|$ and
    $\normtwo{X-X'},\normtwo{Y-Y'}<\varepsilon$. For all $A,B\in\mathscr R_\nu$,
    the Cauchy--Schwarz inequality applied to
    $\tau_\nu(A\alpha_t(B))=\langle A^*\Omega_\nu,\alpha_t(B)\Omega_\nu\rangle$ gives
    \begin{equation}
        \label{eq:mixing_CS}
        \bigl|\tau_\nu(A\alpha_t(B))\bigr|
        \le\normtwo{A^*}\,\normtwo{\alpha_t(B)}
        =\normtwo{A}\,\normtwo{B}\;,
    \end{equation}
    where $\normtwo{A^*}=\normtwo{A}$ by the trace property and
    $\normtwo{\alpha_t(B)}=\normtwo{B}$ by $\tau_\nu\circ\alpha_t=\tau_\nu$.
    We now replace first $X$ by $X'$ and then $Y$ by $Y'$, and apply
    \eqref{eq:mixing_CS} to each of the two resulting terms:
    \begin{equation}
        \begin{aligned}
            \bigl|\tau_\nu(X\alpha_t(Y))-\tau_\nu(X'\alpha_t(Y'))\bigr|
             & \le\bigl|\tau_\nu\bigl((X-X')\alpha_t(Y)\bigr)\bigr|
            +\bigl|\tau_\nu\bigl(X'\alpha_t(Y-Y')\bigr)\bigr|           \\
             & \le\normtwo{X-X'}\,\normtwo{Y}
            +\normtwo{X'}\,\normtwo{Y-Y'}                               \\
             & \le\varepsilon\,(\|X\|+\|Y\|)\;.
        \end{aligned}
    \end{equation}
    The last step uses $\normtwo{Y}\le\|Y\|$ and
    $\normtwo{X'}\le\|X'\|\le\|X\|$. This bound is uniform in $t$. Since also
    $|\tau_\nu(X)-\tau_\nu(X')|\le\normtwo{X-X'}<\varepsilon$, and likewise
    for $Y$, the $\limsup$ of
    $|\tau_\nu(X\alpha_t(Y))-\tau_\nu(X)\tau_\nu(Y)|$ as $t\to\pm\infty$ is
    at most $2\varepsilon(\|X\|+\|Y\|)$, and $\varepsilon$ is arbitrary.
\end{proof}

Physically, wave packets disperse because the spectrum of $h$ is
absolutely continuous, and the correlations between an observable and a
time-evolved one therefore factorize at late times.

\begin{corollary}\label{cor:ergodic}
    The action $\alpha$ is ergodic, i.e.\ the fixed-point algebra
    $\mathscr R_\nu^\alpha\coloneqq\{X\in\mathscr R_\nu\mid\alpha_t(X)=X\
    \text{for all}\ t\}$ is $\mathbb C\mathbf 1$,
    and $\alpha_t$ is outer for every $t\neq0$.\footnote{For the full CAR algebra, criteria for a Bogoliubov automorphism to be
inner were given by Blattner and Araki
\cite{blattner1958automorphic,araki1971quasifree}. They do not directly
imply the outerness of $\alpha_t$ on $\mathscr R_\nu$, since an outer
automorphism of the CAR algebra can become inner when restricted to
gauge-invariant observables. For example, the gauge transformations
$\kappa_\vartheta$ with $\vartheta\notin2\pi\mathbb Z$ are outer on the CAR
algebra but act trivially on $\mathcal A$. We have therefore derived the
outerness directly from the mixing property.}
\end{corollary}

\begin{proof}
    If $\alpha_t(Z)=Z$ for all $t$, then the mixing property of
    \cref{lem:mixing} gives
    $\tau_\nu(Z^*Z)=\tau_\nu(Z^*\alpha_t(Z))\to|\tau_\nu(Z)|^2$, so
    $\normtwo{Z-\tau_\nu(Z)\mathbf 1}=0$ and $Z$ is a multiple of the
    identity. Suppose $\alpha_{t_0}=\operatorname{Ad}v$, i.e.\
    $\alpha_{t_0}(X)=vXv^*$, for some $t_0\neq0$
    and a unitary $v\in\mathscr R_\nu$. Then $\alpha_{nt_0}(v)=v$ for all
    $n\in\mathbb Z$, and mixing gives
    $1=\tau_\nu(v^*\alpha_{nt_0}(v))\to|\tau_\nu(v)|^2$. By the equality case
    of the Cauchy--Schwarz inequality and faithfulness of $\tau_\nu$, $v$ is a multiple
    of the identity, so $\alpha_{t_0}=\mathrm{id}$. This is impossible: applying mixing
    along the sequence $nt_0$ to an arbitrary $X\in\mathscr R_\nu$ gives
    $\tau_\nu(X^*X)=|\tau_\nu(X)|^2$, forcing every $X$ to be a scalar
    by faithfulness of $\tau_\nu$. This contradicts \cref{prop:II1}.
\end{proof}

In physical terms, ergodicity means that $\mathscr R_\nu$ contains no
conserved quantity other than the constants, and outerness means that
no observable in $\mathscr R_\nu$ generates the time evolution.

Pointwise outerness alone, however, does
not guarantee that the crossed product by $\mathbb R$ is a factor; for
this we need the Connes spectrum (Appendix \ref{App: Wstar-dyn}). Physically,
the Arveson spectrum is the set of energies that observables can
transfer to the system (the Bohr frequencies): the operator
$a^*(f)a(g)$ moves a fermion from energy $E_2$ to energy $E_1$ and
carries the frequency $E_1-E_2$.
The Connes spectrum keeps only the frequencies that survive in every
invariant corner $e\mathscr R_\nu e$ cut out by a conserved projection
$e$ in the fixed-point algebra $\mathscr R_\nu^\alpha$ of
\cref{cor:ergodic}, and it does not change when the
Hamiltonian is perturbed by an observable in the algebra. For a finite
system with Hamiltonian $H$, $\operatorname{Sp}(\alpha)$ is the set of
differences of eigenvalues, but $\Gamma(\alpha)=\{0\}$: on the range
of the spectral projection of $H$ for a single eigenvalue, nothing
evolves. Thus $\Gamma(\alpha)=\mathbb R$ means that no conserved
observable can localize the energy, and that the time evolution is not
generated by a many-body Hamiltonian affiliated with $\mathscr R_\nu$. Here $\mathscr R_\nu^\alpha=\mathbb C\mathbf 1$ by
\cref{cor:ergodic}, so the only nonzero such projection is $\mathbf 1$ and
$\Gamma(\alpha)=\operatorname{Sp}(\alpha)$. The following lemma shows
that $\operatorname{Sp}(\alpha)=\mathbb R$.

\begin{lemma}\label{lem:spectrum}
    The Arveson spectrum and the Connes spectrum of $\alpha$
    (see Appendix \ref{App: Wstar-dyn}) are $\operatorname{Sp}(\alpha)=\Gamma(\alpha)=\mathbb R$.
\end{lemma}

\begin{proof}
    Work in the spectral representation of $h$, in which $u_t$ acts by
    multiplication by $e^{\rmi tE}$. Let $E_1,E_2\in\sigma(h)$ and
    $\delta>0$, and choose nonzero $f,g\in\mathfrak h$ with spectral
    supports in $[E_1-\delta,E_1+\delta]$ and $[E_2-\delta,E_2+\delta]$,
    respectively. The operator $A\coloneqq a^*(f)a(g)\in\mathcal A$ is nonzero, since, by \eqref{eq:CAR} and \eqref{eq:npoint},
    $\tau_\nu(A^*A)=\nu(1-\nu)\|f\|^2\|g\|^2+\nu^2|(f,g)|^2>0$. As
    $a^*$ is linear and $a$ is antilinear, $t\mapsto\alpha_t(A)=a^*(u_tf)a(u_tg)$
    only contains frequencies in $[E_1-E_2-2\delta,E_1-E_2+2\delta]$, i.e.\
    $A$ lies in the spectral subspace
    $\mathscr R_\nu^\alpha([E_1-E_2-2\delta,E_1-E_2+2\delta])$ of
    Appendix \ref{App: Wstar-dyn}. Since $\delta$ is arbitrary and
    $\operatorname{Sp}(\alpha)$ is closed, $E_1-E_2\in\operatorname{Sp}(\alpha)$.
    By \eqref{eq:spec_diff} these differences are dense in $\mathbb R$, so
    $\operatorname{Sp}(\alpha)=\mathbb R$. By \cref{cor:ergodic}, the only
    nonzero projection in $\mathscr R_\nu^\alpha$ is $\mathbf 1$, so by the
    definition \eqref{eq:Connes_spectrum} of the Connes spectrum,
    $\Gamma(\alpha)=\operatorname{Sp}(\alpha)=\mathbb R$.
\end{proof}

\subsection{The crossed product is a type II\texorpdfstring{$_\infty$}{infinity} factor}

We define the crossed product (Appendix \ref{app:crossed_product})
\begin{equation}
    \mathscr{N}_\nu \coloneqq \mathscr{R}_\nu \rtimes_\alpha \mathbb{R}\;,
\end{equation}
acting on $L^2(\mathbb R;\mathscr H_\nu)\simeq\mathscr H_\nu\otimes
    L^2(\mathbb R)$ and generated by
\begin{equation}
    (\pi_\alpha(X)\xi)(s) \coloneqq \alpha_{-s}(X)\xi(s)\;, \qquad
    (\lambda(t)\xi)(s) \coloneqq \xi(s-t)\;,
    \qquad X \in \mathscr{R}_\nu\,,\ s,t \in \mathbb{R}\;.
\end{equation}
The unitaries $\lambda(t)$ implement the time evolution,
$\lambda(t)\pi_\alpha(X)\lambda(t)^*=\pi_\alpha(\alpha_t(X))$, so that
$\lambda(t)=e^{\rmi tH}$ for a self-adjoint generator $H$ affiliated with
$\mathscr N_\nu$. Formally, $H$ plays the role of the second-quantized
Hamiltonian $d\Gamma(h)$; we use the capital letter to distinguish it
from the one-particle Hamiltonian $h$. Adjoining $H$ to $\mathscr R_\nu$ may be regarded as
the operator-algebraic counterpart of the emergence of a time
direction. The general facts about crossed products of type II$_1$
factors by $\mathbb R$ used below are collected in
Appendix \ref{App: types in cp}.

It is useful to describe $\mathscr N_\nu$ more explicitly. Let
$\mathcal{K}(\mathbb{R};\mathscr{R}_\nu)$ be the space of strongly
continuous compactly supported $\mathscr{R}_\nu$-valued functions on
$\mathbb{R}$, with the $*$-algebra structure
\begin{equation}
    (A \cdot B)(s) \coloneqq \int_\mathbb{R} A(t)\, \alpha_t(B(s-t))\, dt\;, \qquad
    A^*(s) \coloneqq \alpha_s(A(-s))^*\;.
\end{equation}
The map
\begin{equation}
    \label{eq:hat_A}
    A\mapsto\hat{A} \coloneqq \int_\mathbb{R} \pi_\alpha(A(t))\lambda(t)\, dt
\end{equation}
satisfies $\hat{A}\hat{B} = \widehat{A \cdot B}$ and $\hat{A}^* =
    \widehat{A^*}$, and its image is ultraweakly dense in $\mathscr N_\nu$.
The dual weight $\tilde\tau_\nu$ of $\tau_\nu$ (Appendix \ref{app:crossed_product}) is
the weight on $\mathscr N_\nu$ given on such elements by
\begin{equation}
    \label{eq:dual_trace}
    \tilde\tau_\nu(\hat{A}^*\hat A) =  \tau_\nu\bigl((A^*\cdot A)(0)\bigr)\;,
\end{equation}
i.e.\ informally $\tilde\tau_\nu(\hat A)=\tau_\nu(A(0))$. The identity of
$\mathscr N_\nu$ corresponds to $A(t)=\delta(t)\mathbf 1$, for which this
formula formally gives $\tilde\tau_\nu(\mathbf 1)=\delta(0)=\infty$.
Taking $A(t)=k(t)X$ with $X\in\mathscr R_\nu$ gives
$\hat A=\pi_\alpha(X)\hat k(H)$ with
$\hat k(E)\coloneqq\int k(t)e^{\rmi tE}\,dt$, and informally
$\tilde\tau_\nu(\pi_\alpha(X)\hat k(H))=\tau_\nu(X)\int\hat k(E)\,\frac{dE}{2\pi}$.
Heuristically, $\tilde\tau_\nu$ combines the fixed-density tracial average on
$\mathscr R_\nu$ with a flat density of states $dE/2\pi$ in
the energy $H$; since all energies are weighted equally,
$\tilde\tau_\nu(\mathbf 1)=\infty$.

\begin{theorem}\label{thm:IIinf}
    $\mathscr N_\nu$ is a hyperfinite type II$_\infty$ factor. The dual
    weight $\tilde\tau_\nu$ of $\tau_\nu$ is a faithful normal semifinite trace on
    $\mathscr N_\nu$ with $\tilde\tau_\nu(\mathbf 1)=\infty$.
\end{theorem}

\begin{proof}
    \emph{Factoriality.} The Connes--Takesaki criterion
    \cite[Ch.~III, Corollary~3.4]{ConnesTakesaki:1977} requires full Connes
    spectrum and ergodicity on the center of the original algebra.
    For the action of $\mathbb R$ considered here,
    $\Gamma(\alpha)=\mathbb R$ by \cref{lem:spectrum}. The center
    condition holds because $\mathscr R_\nu$ is a factor by
    \cref{prop:II1}. Therefore $\mathscr N_\nu$ is a factor.

    \emph{Semifiniteness.} The modular group of the dual weight acts as \cite{takesaki2003theory}
    \begin{equation}
        \sigma^{\tilde\tau_\nu}_s(\pi_\alpha(X))=\pi_\alpha(\sigma^{\tau_\nu}_s(X))\;,\qquad
        \sigma^{\tilde\tau_\nu}_s(\lambda(t))=\lambda(t)\,\pi_\alpha\bigl([D(\tau_\nu\circ\alpha_t):D\tau_\nu]_s\bigr)\;.
    \end{equation}
    Since $\tau_\nu$ is a trace and
    $\tau_\nu\circ\alpha_t=\tau_\nu$, the modular group fixes both sets of
    generators. Thus $\tilde\tau_\nu$ is a faithful normal semifinite trace.
    Its restriction to $\lambda(\mathbb R)''\simeq L^\infty(\mathbb R)$ is
    integration against the Lebesgue measure $dE/2\pi$ on the spectrum of
    $H$. Indeed, taking $A(t)=k(t)\mathbf 1$ in \eqref{eq:dual_trace}, we have
    $\hat A=\hat k(H)$, and
    $\tilde\tau_\nu(\hat A^*\hat A)=\int|k(t)|^2\,dt
        =\frac1{2\pi}\int|\hat k(E)|^2\,dE$ by the Plancherel theorem. As an increasing sequence of bounded intervals exhausts
    $\mathbb R$, the corresponding spectral projections of $H$ increase
    to $\mathbf 1$ and their finite traces tend to infinity. Hence
    $\tilde\tau_\nu(\mathbf 1)=\infty$, and $\mathscr N_\nu$ is of type
    I$_\infty$ or II$_\infty$.

    \emph{Type.} By Takesaki duality \cite{MR438149},
    $\mathscr N_\nu\rtimes_{\hat\alpha}\mathbb R\simeq\mathscr R_\nu\vnotimes
        \mathcal B(L^2(\mathbb R))$, a type II$_\infty$ factor. If $\mathscr
        N_\nu$ were of type I, every automorphism would be inner, the dual
    action of $\mathbb R$ could be implemented by a strongly continuous unitary representation in $\mathscr
        N_\nu$, and the crossed product would be isomorphic to $\mathscr
        N_\nu\vnotimes L^\infty(\mathbb R)$, which is not a factor. Hence
    $\mathscr N_\nu$ is of type II$_\infty$. Finally, crossed products of
    hyperfinite algebras by $\mathbb R$ are hyperfinite
    \cite{Connes:1976inj}.
\end{proof}

\section{Second crossed product: scale transformations}
\label{sec:cross_2}

We now construct the second crossed product. By Takesaki's structure
theory \cite{MR438149}, every type III$_1$ factor is the crossed product of a type II$_\infty$ factor by a
one-parameter group of automorphisms that scales the trace (see
Appendix \ref{App: types in cp}). We therefore look for a trace-scaling flow on $\mathscr N_\nu$.

The flow will be obtained by rescaling the energy. For this we need a
stronger assumption on the one-particle Hamiltonian $h$ than in
\cref{sec:cross_1}: its spectrum has to be invariant under rescaling.

\begin{definition}\label{ass:h}
    We say that $h$ has a \emph{scale-free spectrum} if its spectrum
    $\sigma(h)$ satisfies $\sigma(h)=\mathbb R$
    or $\sigma(h)=[0,\infty)$ and the spectrum is purely absolutely
    continuous with uniform multiplicity $n\in\{1,2,\dots,\infty\}$.
    Equivalently, there is a unitary identification
    $\mathfrak h\simeq L^2(\sigma(h),dE)\otimes\mathbb C^n$ under which
    $h$ acts as multiplication by $E$, with $\mathbb C^\infty$ understood
    as $\ell^2(\mathbb N)$.
\end{definition}

The case $\sigma(h)=(-\infty,0]$ is equivalent to $[0,\infty)$ by
$h\to-h$. Examples include the following:
\begin{itemize}
    \item the inverted harmonic oscillator
          $h\coloneqq\frac12(p^2-\lambda^2)$, $p\coloneqq-\rmi\partial_\lambda$, on
          $L^2(\mathbb R,d\lambda)$, with $\sigma(h)=\mathbb R$ and multiplicity two,
          which describes the double-scaled $c=1$ MQM \eqref{eqn:singlethamiltonian};
    \item the IHO on the half-line $L^2(\mathbb R_{>0},d\lambda)$ with Dirichlet
          or Neumann boundary conditions at $\lambda=0$, with $\sigma(h)=\mathbb R$ and
          multiplicity one, which describes the fermions on one side of the
          potential (\cref{App: IHO});
    \item the free particle $h\coloneqq\frac12p^2$ on $L^2(\mathbb R)$, with
          $\sigma(h)=[0,\infty)$ and multiplicity two.
\end{itemize}

A Hamiltonian with a scale-free spectrum satisfies the assumptions of
\cref{sec:cross_1}, since the differences of points of $\mathbb R$ or
$[0,\infty)$ fill $\mathbb R$. From now on, $h$ denotes a one-particle
Hamiltonian with a scale-free spectrum.

The scale-free property itself is not invariant under a shift
$h\to h+c\mathbf 1$. For the IHO it is preserved, since
$\sigma(h)=\mathbb R$ is invariant under translations and $h+c\mathbf 1$ is
unitarily equivalent to $h$. For the free particle, $\sigma(h)=[0,\infty)$
is shifted to $[c,\infty)$, which is not scale-invariant for $c\neq0$. The
results of this section nevertheless hold for $h+c\mathbf 1$, since it
generates the same action $\alpha$ on $\mathscr R_\nu$ as $h$. It is
therefore enough that $h$ has a scale-free spectrum up to an additive
constant.

\subsection{A trace-scaling flow from the energy scale}

Every Bogoliubov automorphism considered here preserves the trace
$\tau_\nu$ on $\mathscr R_\nu$. On $\mathscr N_\nu$, however, the trace
$\tilde\tau_\nu$ involves Lebesgue measure on the spectrum of $H$.
Rescaling energy changes this measure. The following lemma shows
how such a rescaling is compatible with the dynamics.

\begin{lemma}\label{lem:dilation}
    There is a strongly continuous one-parameter group of unitaries $V_s$
    on $\mathfrak h$ with
    \begin{equation}
        \label{eq:V_scaling}
        V_s\,h\,V_s^*=e^{2s}h\;,\qquad\text{hence}\qquad V_su_tV_s^*=u_{e^{2s}t}\;.
    \end{equation}
\end{lemma}

\begin{proof}
    By \cref{ass:h}, $\mathfrak h\simeq
        L^2(\sigma(h),dE)\otimes\mathbb C^n$ with $h$ acting by multiplication by
    $E$, and $\sigma(h)$ is invariant under $E\mapsto e^{2s}E$. Define $(V_s\psi)(E)\coloneqq e^{s}\psi(e^{2s}E)$. Then
    $V_s$ is a strongly continuous unitary group, and $V_shV_s^*=e^{2s}h$.
\end{proof}

For the free particle, $V_s$ can be taken to be the dilation
$(V_s\psi)(x)=e^{-s/2}\psi(e^{-s}x)$, under which $p\to e^{s}p$ and
hence $h\to e^{2s}h$. For the IHO, a dilation of the eigenvalue coordinate cannot achieve
this rescaling, since $\lambda\to c\lambda$ rescales $p^2$ and $\lambda^2$
oppositely; $V_s$ is then a dilation in the energy representation.

Let $\beta_s\coloneqq \gamma_{V_s}$ be the corresponding Bogoliubov
automorphisms of \cref{sec:CAR}, i.e.\ $\beta_s(a(f))=a(V_sf)$. By \cref{lem:quasifree} they
preserve $\tau_\nu$ and define a $W^*$-dynamical system
$(\mathscr R_\nu,\mathbb R,\beta)$, and by \eqref{eq:V_scaling}
\begin{equation}
    \label{eq:beta_alpha}
    \beta_s\circ\alpha_t\circ\beta_s^{-1}=\alpha_{e^{2s}t}\;.
\end{equation}
In other words, $\alpha$ and $\beta$ form an action of the
affine group of the real line (the $ax+b$ group) on $\mathscr R_\nu$.

\begin{proposition}\label{prop:theta}
    The unitaries $W_s$ on $L^2(\mathbb R;\mathscr H_\nu)$ defined by
    \begin{equation}
        (W_s\xi)(t)\coloneqq e^{-s}\,U_{\beta_s}\,\xi(e^{-2s}t)\;,
    \end{equation}
    where $U_{\beta_s}$ is the unitary implementing $\beta_s$ on $\mathscr
        H_\nu$, form a strongly continuous unitary group, and
    $\theta_s\coloneqq \operatorname{Ad}W_s$ restricts to an action of $\mathbb R$ on
    $\mathscr N_\nu$ with
    \begin{equation}
        \label{eq:theta}
        \theta_s(\pi_\alpha(X))=\pi_\alpha(\beta_s(X))\;,\qquad
        \theta_s(\lambda(t))=\lambda(e^{2s}t)\;.
    \end{equation}
    The action scales the trace:
    \begin{equation}
        \label{eq:trace_scaling}
        \tilde\tau_\nu\circ\theta_s=e^{-2s}\,\tilde\tau_\nu\;.
    \end{equation}
\end{proposition}

\begin{proof}
    The relations \eqref{eq:theta} follow by direct computation using
    \eqref{eq:beta_alpha}. For instance,
    \begin{equation}
        (W_s\pi_\alpha(X)W_s^*\xi)(t)
        =\beta_s\bigl(\alpha_{-e^{-2s}t}(X)\bigr)\xi(t)
        =\alpha_{-t}\bigl(\beta_s(X)\bigr)\xi(t)
        =(\pi_\alpha(\beta_s(X))\xi)(t)\;,
    \end{equation}
    and similarly $W_s\lambda(t)W_s^*=\lambda(e^{2s}t)$. Hence $\theta_s$
    maps the generators of $\mathscr N_\nu$ into $\mathscr N_\nu$, and so
    does $\theta_{-s}$. For the trace scaling, note that $\tilde\tau_\nu\circ\theta_s$ is again a faithful
    normal semifinite trace on the factor $\mathscr N_\nu$, hence equal to
    $c_s\tilde\tau_\nu$ for some $c_s>0$. Since $\theta_s$ maps the generator $H$
    of $\lambda$ to $e^{2s}H$, it maps the spectral projection $1_I(H)$ for
    an interval $I$ to $1_{e^{-2s}I}(H)$, and $\tilde\tau_\nu$ restricted to
    $\lambda(\mathbb R)''$ is the Lebesgue measure $dE/2\pi$ on the
    spectrum of $H$ (proof of \cref{thm:IIinf}). Evaluating on $1_I(H)$ gives $c_s=e^{-2s}$.
\end{proof}

Physically, $\theta_s$ is a change of the unit of energy: it rescales
$H\to e^{2s}H$, and correspondingly $t\to e^{2s}t$ in
$\lambda(t)=e^{\rmi tH}$. Such a rescaling is possible because a
scale-free spectrum has no intrinsic energy scale. The trace
$\tilde\tau_\nu$ combines $\tau_\nu$ with Lebesgue measure
$dE/2\pi$ on the spectrum of $H$, and therefore carries the dimension of
energy; for instance, the trace of the spectral projection of $H$ onto
an energy window is proportional to the width of the window. This agrees with the scaling \eqref{eq:trace_scaling}. In a type II$_\infty$ factor, the trace of a projection plays
the role of a number of states, and its logarithm that of an entropy.
The flow $\theta_s$ thus shifts the logarithm of the trace of every
nonzero finite-trace projection by $-2s$.
Since inner automorphisms preserve the trace, such a shift cannot be
implemented by a unitary in $\mathscr N_\nu$, which is why the second
crossed product adjoins a new operator.

\subsection{The second crossed product is the hyperfinite type III\texorpdfstring{$_1$}{1} factor}

We define
\begin{equation}
    \mathscr M_\nu\coloneqq \mathscr N_\nu\rtimes_\theta\mathbb R\;,
\end{equation}
generated by $\pi_\theta(\mathscr N_\nu)$ and the unitaries
$\lambda_\theta(s)$ implementing $\theta$ (Appendix \ref{app:crossed_product}).

\begin{theorem}\label{thm:III1}
    $\mathscr M_\nu$ is the hyperfinite type III$_1$ factor.
\end{theorem}

\begin{proof}
    Let $\psi_\nu$ be the dual weight of $\tilde\tau_\nu$ on $\mathscr M_\nu$. As in
    the proof of \cref{thm:IIinf}, its modular group acts trivially on
    $\pi_\theta(\mathscr N_\nu)$, while on the implementing unitaries
    $\lambda_\theta(s)$ it acts by the Connes cocycle
    $[D(\tilde\tau_\nu\circ\theta_s):D\tilde\tau_\nu]_r=e^{-2\rmi rs}$, which follows from
    \eqref{eq:trace_scaling}. Hence the modular flow of $\psi_\nu$ is the dual
    action, $\sigma^{\psi_\nu}_r=\hat\theta_{-2r}$. By Takesaki duality, the
    crossed product of $\mathscr M_\nu$ by its modular flow, i.e.\ its
    continuous core, is
    $\mathscr M_\nu\rtimes_{\hat\theta}\mathbb R\simeq\mathscr N_\nu\vnotimes
        \mathcal B(L^2(\mathbb R))$, and under this isomorphism the dual action
    corresponds to $\theta_s\otimes\operatorname{Ad}\rho_s$ for a unitary
    one-parameter group $\rho_s$ on $L^2(\mathbb R)$. The flow of weights of
    $\mathscr M_\nu$ is the restriction of this action to the center of the
    core \cite{ConnesTakesaki:1977}. Since $\mathscr N_\nu$ is a factor
    (\cref{thm:IIinf}), the center of the core is trivial. The center of
    $\mathscr M_\nu$ is fixed by $\sigma^{\psi_\nu}$, hence commutes with the
    unitaries implementing the modular flow in the core, and is contained in
    the center of the core; therefore $\mathscr M_\nu$ is a factor. It is
    not semifinite: otherwise its modular flow would be inner, and the core
    would be isomorphic to $\mathscr M_\nu\vnotimes L^\infty(\mathbb R)$,
    which has a nontrivial center. Hence $\mathscr M_\nu$ is a type III
    factor with trivial flow of weights, i.e.\ of type III$_1$. Moreover,
    $\mathscr M_\nu$ is hyperfinite, being a crossed product of a
    hyperfinite algebra by $\mathbb R$, and by Haagerup's theorem
    \cite{Haagerup:1987} it is the unique hyperfinite type III$_1$ factor.
\end{proof}

The absence of a faithful normal semifinite trace on $\mathscr M_\nu$
can be understood heuristically as follows.
Such a trace on $\mathscr M_\nu$ would be invariant under the inner
automorphisms $\operatorname{Ad}\lambda_\theta(s)$, which act on
$\mathscr N_\nu$ as $\theta_s$. But $\theta_s$ rescales the trace of
$\mathscr N_\nu$, which is unique up to normalization. Once the change
of the unit of energy is included in the algebra, there is no longer an
invariant way of counting states.

By Takesaki duality, the continuous core of $\mathscr M_\nu$ is
isomorphic to a stabilization of $\mathscr N_\nu$, and the trace-scaling
flow $\theta$ is recovered up to stabilization and normalization as the
dual of the modular flow; our notation $\mathscr M=\mathscr N\rtimes_\theta\mathbb R$
for a type III factor and its core follows \cite{MR438149,takesaki2003theory}.
In particular, $\mathscr M_\nu$ is isomorphic to the
local current algebras of the two-dimensional free massless scalar of
\cref{prop:half_line}, as well as to the local algebras of relativistic QFTs satisfying the relevant
hyperfiniteness and type III$_1$ assumptions \cite{Buchholz:1986bg,Haagerup:1987}.

\subsection{Heuristic relation to the collective field}
\label{sec:interpretation}

The results of \cref{sec:largeN,sec:cross_1} and of this section hold for
any free fermion system with a scale-free one-particle spectrum, and
since the hyperfinite type III$_1$ factor is unique, the isomorphism
class of $\mathscr M_\nu$ alone carries little information about the $c=1$ model. In this
subsection we discuss how the two crossed products might be related to
the emergent time and space of the collective field theory of
\cref{sec:c1}. The discussion is heuristic, and we point out its
limitations at the end.

The first crossed product adjoins to $\mathscr R_\nu$ the generator $H$ of
time translations, which is not affiliated with $\mathscr R_\nu$. The
second one implements a change in the energy scale: $\theta_s$ rescales
$H\to e^{2s}H$. For the IHO, a change in the energy scale is related to
a change of the Fermi level. In the double-scaled MQM
\eqref{eqn:singlethamiltonian}, we measure energies in units of the
oscillator frequency. The dimensionless Fermi-level parameter is then
$\smu$, the depth of the Fermi level below the potential maximum.
For an inverted oscillator with frequency parameter $\omega$ and
Hamiltonian $h_\omega\coloneqq\frac12(p^2-\omega^2\lambda^2)$,
the unitary dilation $\lambda\to\lambda/\sqrt\omega$, $p\to\sqrt\omega\,p$
maps $h_\omega$ to $\omega h_1$, which is the image of $h_1$ under $V_s$
with $e^{2s}=\omega$. Hence $\theta_s$, combined with the unitary dilation
of the eigenvalue coordinate (a Bogoliubov automorphism preserving
$\tau_\nu$), relates the system with $\omega=1$ to that with
$\omega=e^{2s}$. At fixed physical Fermi energy, the dimensionless
depth therefore changes as $\smu\to e^{-2s}\smu$. Here energies are measured
from the top of the potential; rescaling $h+\smu\mathbf 1$ would instead
keep the Fermi level fixed. By the zero-mode
argument of \cref{sec:c1} and the asymptotic formula \eqref{eq:q_asymp},
this rescaling translates the time-of-flight coordinate at fixed
large $\lambda$, to leading order,
\begin{equation}
    \smu\to e^{-2s}\smu
    \qquad\Longleftrightarrow\qquad
    q\to q+s\;.
\end{equation}
This suggests relating the parameter of the second crossed product to
the emergent spatial coordinate. In the realization of the crossed
product on $L^2(\mathbb R_s;L^2(\mathbb R_t;\mathscr H_\nu))$, an element
$Y\in\mathscr N_\nu$ acts by $(\pi_\theta(Y)\xi)(s)=\theta_{-s}(Y)\xi(s)$,
i.e.\ it is transported to the scale $s$ by the flow $\theta_{-s}$.
We summarize this heuristic correspondence in \cref{tbl:summary}.

\begin{table}[htbp]
    \caption{Heuristic correspondence suggested by the $c=1$ model. The
        operator-algebraic statements in the right column hold for any free
        fermion system with a scale-free spectrum; the identifications in the
        last two rows are heuristic.}
    \label{tbl:summary}
    \begin{center}
        \begin{tabular}{c|c}
            \hline
            Matrix model / collective field          & Operator algebra                                                           \\
            \hline\hline
            $N$ fermions, filling fraction $\nu=\lim N/m$ & tracial state $\tau_\nu$, $\mathscr R_\nu$ (II$_1$)                        \\
            \hline
            time $t$, Hamiltonian $h$                & $\alpha_t$, $\lambda(t)=e^{\rmi tH}$, $\mathscr N_\nu$ (II$_\infty$)       \\
            \hline
            energy scale, Fermi level $-\smu$        & trace-scaling flow $\theta_s$, $\tilde\tau_\nu\circ\theta_s=e^{-2s}\tilde\tau_\nu$ \\
            \hline
            time-of-flight coordinate $q$            & parameter $s$ of $\theta$, $\mathscr M_\nu$ (III$_1$)                      \\
            \hline
        \end{tabular}
    \end{center}
\end{table}

This correspondence has several limitations, and we use the $c=1$ model
only as a guide:
\begin{itemize}
    \item The construction does not depend on the details of the IHO: the
          same sequence of algebras is obtained for any one-particle Hamiltonian
          with a scale-free spectrum, e.g.\ for the free particle, which has no
          relation to the $c=1$ string and no Liouville direction.
    \item The state $\tau_\nu$ is invariant under all Bogoliubov
          automorphisms and does not encode the Fermi sea, the Fermi level
          $-\smu$, or the background density $\rho_0$. The relation between $\theta$
          and the change of $\smu$ above therefore holds only at the level of the
          dynamics, not of the state.
    \item The flow $\theta_s$ does not commute with the time translations:
          by \eqref{eq:beta_alpha} and \eqref{eq:theta}, it rescales time,
          $t\to e^{2s}t$, and the associated actions $\alpha$ and $\beta$ on $\mathscr R_\nu$
          form an action of the $ax+b$ group. A translation $q\to q+s$ in a static background, by
          contrast, would commute with time translations. The flow $\theta$ is
          thus closer to a scale (or renormalization-group) transformation than to
          a spatial translation. In fact, any trace-scaling automorphism of
          $\mathscr R_\nu\rtimes_\alpha\mathbb R$ that maps $\pi_\alpha(\mathscr R_\nu)$
          to itself and $\lambda(t)$ to $\lambda(ct)$ times a phase must have $c\neq1$,
          since the trace only depends on $\lambda(\mathbb R)''$ through the
          Lebesgue measure on the spectrum of $H$.
    \item One may object that the two $\mathbb R$-actions are put in by
          hand. The action $\alpha$ is already present at finite $N$, and only its
          outerness emerges in the large-$N$ limit. At finite $N$, the time evolution on $\mathscr A_N$ is
          inner, $\alpha_t=\mathrm{Ad}\,e^{\rmi t\,d\Gamma(h)}$, and the crossed
          product adds only an abelian tensor factor,
          $\mathscr A_N\rtimes_\alpha\mathbb R\simeq\mathscr A_N\vnotimes
              L^\infty(\mathbb R)$. In the large-$N$ limit, by contrast, the
          Hamiltonian is no longer affiliated with $\mathscr R_\nu$, and
          $\alpha_t$ is outer for every $t\neq0$. The flow $\theta$ is an action on the first crossed product, and we have not
          derived it from the matrix model. Nevertheless, once $\mathscr M_\nu$ is
          constructed, its dual action $\hat\theta$ coincides, up to
          normalization, with the modular flow of $\psi_\nu$, which by Connes'
          cocycle theorem \cite{Connes:1973cl} is intrinsic to $\mathscr M_\nu$ up
          to inner automorphisms. By Takesaki duality (see \eqref{eq:N_from_M}),
          the pair $(\mathscr N_\nu,\theta)$ is in turn recovered, up to
          stabilization, as the continuous core of $\mathscr M_\nu$ with its dual
          flow. In this stabilized sense, the second $\mathbb R$-action is determined by
          $\mathscr M_\nu$ itself.
    \item \cref{thm:III1} establishes an isomorphism between $\mathscr
              M_\nu$ and the local current algebras of the free collective field only
          abstractly, through the uniqueness of the hyperfinite III$_1$ factor. A
          concrete identification of $\mathscr M_\nu$ with the algebra of a
          particular region of the emergent spacetime, e.g.\ a causal diamond or
          a wedge adjacent to the Liouville wall, remains open.
\end{itemize}

\section{Discussion}
\label{sec:discussion}

We have proposed using the type classification of von Neumann
algebras as a criterion for the emergence of spacetime from matrix
degrees of freedom. Motivated by the free fermion description of
$c=1$ matrix quantum mechanics, we constructed the hyperfinite type
III$_1$ factor in three steps. For free fermions, the large-$N$ limit
of the normalized trace in a finite-mode truncation at fixed filling
fraction yields the
hyperfinite type II$_1$ factor $\mathscr R_\nu$. If the one-particle
Hamiltonian has a scale-free spectrum, the crossed product by time
translations yields a type II$_\infty$ factor $\mathscr N_\nu$.
Rescaling energy then induces a trace-scaling flow on $\mathscr N_\nu$.
The crossed product by this flow is the hyperfinite type III$_1$
factor $\mathscr M_\nu$. In the $c=1$ model, the relation between this
second crossed product and the emergent time-of-flight (Liouville)
direction remains heuristic. We end with several open questions.

\paragraph{Takesaki duality and $1/N$ corrections.}
The crossed product $\mathscr M_\nu$ carries the dual action $\hat\theta$,
which coincides (up to normalization) with the modular flow of the dual
weight $\psi_\nu$ (proof of \cref{thm:III1}). By Takesaki duality
\cite{MR438149} and the stability of type II$_\infty$ factors,
\begin{equation}
    \label{eq:N_from_M}
    \mathscr M_\nu\rtimes_{\hat\theta}\mathbb R\simeq\mathscr N_\nu\vnotimes
    \mathcal B(L^2(\mathbb R))\simeq\mathscr N_\nu\;.
\end{equation}
This is the construction of \cite{Witten:2021unn,Chandrasekaran:2022cip},
in which a type II algebra is obtained from a type III$_1$ algebra by
taking the crossed product by the modular flow, physically interpreted as
the inclusion of gravitational ($1/N$) effects or of an observer; our
construction runs in the opposite direction, starting from type I
algebras. In the $c=1$ model, the generator of the dual action would be
conjugate to $\log\smu$, and one may speculate that the crossed product
\eqref{eq:N_from_M} describes the inclusion of a dynamical Fermi level,
whose fluctuations become relevant at finite $\smu$, where
$g_{\mathrm{str}}\sim1/\smu$ controls the interactions in
\eqref{eqn:hscalar}. This speculation relies on the specific relation
$g_{\mathrm{str}}\sim1/\smu$ of the $c=1$ string; we do not claim that
$1/N$ corrections in general matrix models are gravitational.

\paragraph{Relation to the Fermi sea and local algebras.}
Our construction starts from the tracial state $\tau_\nu$ rather than
from the Fermi sea. It would be important to relate the two. A
natural intermediate step is the gauge-invariant quasi-free state with
a nonconstant one-particle density operator $T=f(h)$, e.g.\ a Fermi--Dirac distribution
$T_{\sbeta}=(1+e^{\sbeta(h+\smu(\sbeta))})^{-1}$. On the
gauge-invariant algebra, its modular flow is the time evolution up to
rescaling and orientation, and its GNS algebra is expected to be of
type III$_1$ \cite{ArakiWoods:1968}. To obtain $\tau_\nu$ at high
temperature, choose $\smu(\sbeta)$ so that
$\sbeta\smu(\sbeta)\to\log((1-\nu)/\nu)$ as $\sbeta\to0$.
Then $T_{\sbeta}$ converges strongly to $\nu\mathbf 1$, and the
restricted quasi-free states converge in the weak-* topology to
$\tau_\nu$. At fixed
$\smu$, the high-temperature filling fraction is $1/2$.
If $\smu(\sbeta)\to\smu_0$ as $\sbeta\to\infty$, the
low-temperature limit is the quasi-free state whose density is the
spectral projection of $h$ onto energies below $-\smu_0$. In a
one-sided realization of the IHO, this is the Fermi sea discussed in
\cref{sec:c1}. Such a state would encode the Fermi level. However, Hamiltonians with the
same spectrum and multiplicity are unitarily equivalent, so the algebra
and the state alone would not distinguish the IHO from other such
Hamiltonians. The background density $\rho_0$ and the time-of-flight
coordinate require in addition the position representation of
$\mathfrak h$. Such a state may also allow one to
identify the resulting type III$_1$ factor with the algebra of a
concrete region of the emergent spacetime.

\paragraph{Interactions.}
The free fermions admit a free collective field description in the
weak-coupling limit $\smu\to\infty$. Since the fermion description
is exact in the double-scaling limit, the operator-algebraic statements
are exact for the free fermion description of the $c=1$ MQM. Any relation to the collective field,
however, relies on the asymptotic region where the cubic interaction
is negligible, and on the reflecting boundary condition at the turning
point.

\paragraph{Multi-matrix models.}
It would be interesting to extend this analysis to multi-matrix models,
in particular to the BFSS and IKKT matrix models
\cite{Banks:1996vh,Ishibashi:1996xs}. A natural starting point is
provided by noncommutative geometries arising as classical backgrounds
of matrix models. For example, the noncommutative torus
$A_\Theta$, generated by unitaries with
$U_jU_k=e^{2\pi\rmi\Theta_{jk}}U_kU_j$ \cite{Connes:1997cr}, gives the
hyperfinite type II$_1$ factor in the GNS representation of its
canonical trace when the latter is extremal, as for the
two-dimensional torus with an irrational deformation parameter. In
string theory, the continuous
range of the trace on this factor has been related to the decay of
D-branes on a noncommutative torus \cite{Bars:2000yv}, while the
noncommutative plane
gives a type I$_\infty$ factor in its irreducible representation. Thus
the appearance of a noncommutative geometry does not by itself produce
a type II$_\infty$ or type III$_1$ factor; an additional large-$N$
limit, choice of state, or dynamics is needed. Our results suggest
that the main problems are to identify the appropriate large
$N$ observable algebra and state, to establish its semifinite factor
structure, and to derive a trace-scaling action from the dynamics of
the matrix model, e.g.\ from a family of backgrounds with different
noncommutativity or compactification scales. Such a flow would formally
resemble a renormalization-group flow, as does the energy rescaling in
this paper.

\section*{Acknowledgements}

We thank Robert Brandenberger for stimulating
discussions. Part of this work was presented at the conference
``Holography and Observables in Quantum Gravity,'' RIKEN iTHEMS,
November 2026. We thank the organizers and participants for valuable
feedback.
This work was supported in part by the World Premier
International Research Center Initiative (WPI), MEXT, Japan. MY was
also supported in part by the JSPS KAKENHI Grant No.\ 23K25865; by JST,
Japan (CREST Grant No.\ JPMJCR26XA, Moonshot R\&D Grant No.\
JPMJMS256E); and by IBM--UTokyo sponsored research.
The authors used AI tools (Anthropic Claude Code and OpenAI Codex) to revise the text
of this manuscript, to organize the literature, to check the
proofs and references, and to write the Lean formalization
\cite{LeanRepo}. All text, claims, and references in this manuscript were checked and revised by the authors. The accompanying Lean code is provided as-is for transparency and reproducibility (see
the end of \cref{sec:intro}).

\appendix

\section{Operator algebra basics}
\label{app:OA}

In this appendix we briefly summarize the basic concepts of operator
algebras used in the main text. We refer to
\cite{takesaki2003theory,BratteliRobinson2} for details.

\subsection{von Neumann algebras and their types}\label{app:types}

Let $\mathscr H$ be a Hilbert space and $\mathcal B(\mathscr H)$ the
algebra of all bounded operators on $\mathscr H$. The commutant of a
subset $S\subset\mathcal B(\mathscr H)$ is
$S'\coloneqq\{X\in\mathcal B(\mathscr H)\mid XY=YX\ \text{for all}\ Y\in S\}$.
A \emph{von Neumann algebra} is a $*$-subalgebra
$\mathscr M\subset\mathcal B(\mathscr H)$ containing $\mathbf 1$ with
$\mathscr M=\mathscr M''$. Equivalently, $\mathscr M$ is closed under
weak limits, i.e.\ limits in the sense of matrix elements
$\langle\xi,X_i\eta\rangle$. For a $*$-algebra $S$ of operators
containing $\mathbf 1$, the double commutant $S''$ is the smallest von
Neumann algebra containing $S$, and $S$ is weakly dense in it. In
particular, for a representation $\pi$ of a $C^*$-algebra $\mathcal A$,
the algebra $\pi(\mathcal A)''$ depends on the representation, and hence
on the state from which it is constructed. The tensor product
$\mathscr M_1\vnotimes\mathscr M_2$ is the von Neumann algebra generated
by the operators $X_1\otimes X_2$ on $\mathscr H_1\otimes\mathscr H_2$.

The center of $\mathscr M$ is $\mathcal Z(\mathscr M)\coloneqq\mathscr
    M\cap\mathscr M'$, and $\mathscr M$ is a \emph{factor} if its center
consists of the multiples of $\mathbf 1$. An automorphism of $\mathscr M$
is \emph{inner} if it is of the form $\operatorname{Ad}v:X\mapsto vXv^*$
for a unitary $v\in\mathscr M$, and \emph{outer} otherwise. A
self-adjoint, possibly unbounded, operator $H$ is \emph{affiliated} with
$\mathscr M$ if $e^{\rmi tH}\in\mathscr M$ for all $t$. Thus a time
evolution $X\mapsto e^{\rmi tH}Xe^{-\rmi tH}$ is inner if its generator is
affiliated with the algebra.

A state $\omega$ on $\mathscr M$ is \emph{normal} if it is given by a
density matrix on $\mathscr H$, $\omega(X)=\Tr(\rho X)$, and
\emph{faithful} if $\omega(X^*X)=0$ implies $X=0$. A \emph{weight}
$\varphi$ is an additive, positively homogeneous map on the positive cone
that may take the value $+\infty$. It is \emph{semifinite} if the elements
$X$ with $\varphi(X^*X)<\infty$ are weakly dense in $\mathscr M$. A
\emph{trace} is a weight $\tau$ with $\tau(X^*X)=\tau(XX^*)$ for all
$X$. The basic example is the ordinary trace $\Tr$ on
$\mathcal B(\mathscr H)$, which is semifinite, and infinite on
$\mathbf 1$ if $\mathscr H$ is infinite-dimensional.

Factors are classified into types according to their traces
\cite{MurrayvonNeumann:1936}. A factor is of \emph{type I} if it is
isomorphic to $\mathcal B(\mathscr K)$ for a Hilbert space $\mathscr K$
(type I$_n$ if $\dim\mathscr K=n$, and type I$_\infty$ if $\mathscr K$ is
infinite-dimensional). This is the setting of ordinary quantum
mechanics, with pure states and density matrices. A factor is of
\emph{type II$_1$} if it is infinite-dimensional and has a faithful
normal tracial state $\tau$. The state $\tau$ plays the role of a
maximally mixed state, and the traces of projections take all values in
$[0,1]$. A factor is of \emph{type II$_\infty$} if it is not of type I
and has a faithful normal semifinite trace with
$\tau(\mathbf 1)=\infty$; such a factor is isomorphic to the tensor product of a type
II$_1$ factor with $\mathcal B(\mathscr K)$, and its trace is unique up
to a positive multiple. A factor is of \emph{type III} if it has no
faithful normal semifinite trace. Factors of types I and II are called
semifinite.

A faithful normal state (or semifinite weight) $\varphi$ on $\mathscr M$
determines a one-parameter group of automorphisms $\sigma^\varphi_t$ of
$\mathscr M$, the \emph{modular flow}, with respect to which $\varphi$
satisfies the KMS condition. For a density matrix $\rho$ on a type I factor,
$\sigma^\varphi_t(X)=\rho^{\rmi t}X\rho^{-\rmi t}$. The modular flow is
trivial if and only if $\varphi$ is a trace. The modular flows of two
faithful normal semifinite weights $\varphi,\psi$ differ by inner automorphisms,
$\sigma^\psi_t=\operatorname{Ad}w_t\circ\sigma^\varphi_t$, where the
unitaries $w_t=[D\psi:D\varphi]_t\in\mathscr M$ form the \emph{Connes
    cocycle} \cite{Connes:1973cl}. The notation is that of a
Radon--Nikodym derivative: for density matrices $\rho_\psi,\rho_\varphi$
on a type I factor, $[D\psi:D\varphi]_t=\rho_\psi^{\rmi t}\rho_\varphi^{-\rmi t}$.
A factor is semifinite if and only if
its modular flow is inner. Type III factors are further classified into
types III$_\lambda$, $0\le\lambda\le1$ \cite{Connes:1973cl}. The crossed
product of a type III factor by its modular flow is a type II$_\infty$
algebra, called the \emph{continuous core}, and the factor is of type
III$_1$ if and only if its continuous core is a factor
\cite{MR438149}.

A von Neumann algebra on a separable Hilbert space is
\emph{hyperfinite} if it is generated by an increasing sequence of
finite-dimensional $*$-subalgebras. There is a unique hyperfinite factor
of type II$_1$ \cite{MurrayvonNeumann:1943}, of type II$_\infty$
\cite{Connes:1976inj}, and of type III$_1$ \cite{Haagerup:1987}. For
hyperfinite factors of these types, the type therefore determines the
algebra up to isomorphism. For introductions aimed at physicists, see
\cite{Witten:2018zxz,Sorce:2023fdx}.

\subsection{GNS construction}\label{App: GNS cons}

Let $\mathcal{A}$ be a unital $C^{*}$-algebra. A state $\omega$ is a
linear map $\omega: \mathcal{A}\to \mathbb{C}$ satisfying
$\omega(a^* a) \ge 0$ for all $a \in \mathcal{A}$ and $\omega(1)=1$.
Given $(\mathcal{A}, \omega)$, the GNS construction gives a triple
$(\mathscr{H}_{\omega}, \pi_{\omega}, \Omega_{\omega})$ consisting of
\begin{itemize}
    \item a Hilbert space $\mathscr{H}_{\omega}$, the completion of
          $\mathcal{A}/\mathcal{I}_{\omega}$ with respect to the inner product
          $\langle [a],[b]\rangle_\omega \coloneqq \omega(a^*b)$, where
          $\mathcal{I}_{\omega}\coloneqq \{ a\in \mathcal{A} \mid \omega(a^* a) =0 \}$ is
          the null left ideal;
    \item a $*$-representation $\pi_{\omega}$ of $\mathcal{A}$ on
          $\mathscr{H}_\omega$, $\pi_\omega(a)[b]\coloneqq[ab]$;
    \item a cyclic vector $\Omega_{\omega}\coloneqq[1]\in \mathscr{H}_{\omega}$,
\end{itemize}
such that $\omega(a) = \langle \Omega_{\omega}, \pi_{\omega}(a)
    \Omega_{\omega} \rangle$ for all $a\in \mathcal{A}$. If $\omega$ is a
trace, $\omega(ab)=\omega(ba)$, then $\Omega_\omega$ is also separating
for $\pi_\omega(\mathcal A)''$, and $\omega$ extends to a faithful normal
tracial state on $\pi_\omega(\mathcal A)''$.

\subsection{\texorpdfstring{$W^*$}{W*}-dynamical systems and spectra}\label{App: Wstar-dyn}

Let $\mathscr{N}$ be a von Neumann algebra and $G$ a locally compact
group. A $W^*$-dynamical system is a triple $(\mathscr{N},G,\alpha)$,
where $\alpha:G\to\operatorname{Aut}(\mathscr{N})$,
$g\mapsto\alpha_g$, is a group homomorphism which is
point-ultraweakly continuous: for every $a\in\mathscr{N}$ and every
normal functional $\varphi\in\mathscr{N}_*$, the function
$g\mapsto\varphi(\alpha_g(a))$ is continuous. A covariant
representation of $(\mathscr{N},G,\alpha)$ on a Hilbert space
$\mathscr{K}$ consists of a normal representation
$\pi:\mathscr{N}\to\mathcal{B}(\mathscr{K})$ and a strongly continuous
unitary representation $U:G\to\mathcal{U}(\mathscr{K})$ with
$U_g\pi(a)U_g^* = \pi(\alpha_g(a))$.

Now let $G=\mathbb R$. For $f\in L^1(\mathbb R)$ and $a\in\mathscr N$,
let $\alpha_f(a)\coloneqq\int f(t)\alpha_t(a)\,dt$, and denote by $\hat f(k)\coloneqq\int f(t)e^{\rmi tk}\,dt$ the
Fourier transform of $f$, with the sign convention used in the main text. The \emph{spectrum} of an element
$a\in\mathscr N$ is the set $\operatorname{Sp}_\alpha(a)$ of
$k\in\mathbb R$ such that $\alpha_f(a)\neq0$ for every
$f\in L^1(\mathbb R)$ with $\hat f(k)\neq0$, and for a closed set
$S\subset\mathbb R$ the \emph{spectral subspace}
$\mathscr N^\alpha(S)\coloneqq\{a\in\mathscr N\mid
    \operatorname{Sp}_\alpha(a)\subset S\}$ consists of the elements whose
``frequencies'' lie in $S$. The \emph{Arveson spectrum}
$\operatorname{Sp}(\alpha)$ is the set of $k\in\mathbb R$ such that
$\alpha_f\neq0$ for every $f$ with $\hat f(k)\neq0$ \cite{Arveson:1974};
equivalently, $k\in\operatorname{Sp}(\alpha)$ if
$\mathscr N^\alpha(\bar U)\neq\{0\}$ for every neighborhood $U$ of $k$. For a nonzero projection $e$ in the
fixed-point algebra $\mathscr N^\alpha$, let $\alpha^e$ be the
restriction of $\alpha$ to $e\mathscr Ne$. The \emph{Connes spectrum}
is
\begin{equation}
    \label{eq:Connes_spectrum}
    \Gamma(\alpha)\coloneqq\bigcap_{e}\operatorname{Sp}(\alpha^e)\;,
\end{equation}
where the intersection is over all nonzero projections
$e\in\mathscr N^\alpha$ (for factors one can restrict to projections in
the center of $\mathscr N^\alpha$) \cite{Connes:1973cl}. If $\mathscr
    N^\alpha=\mathbb C\mathbf 1$, then $\Gamma(\alpha)=\operatorname{Sp}(\alpha)$.

\subsection{Crossed product}
\label{app:crossed_product}

Let $(\mathscr{N},\mathbb{R},\theta)$ be a $W^*$-dynamical system with
$\mathscr{N}$ acting on $\mathscr{H}$. The crossed product acts on
$L^2(\mathbb{R};\mathscr{H})\simeq L^2(\mathbb{R})\otimes\mathscr{H}$.
For $a\in\mathscr{N}$ and $s\in\mathbb{R}$, define
\begin{align}
    \bigl(\pi_\theta(a)\xi\bigr)(t) \coloneqq\theta_{-t}(a)\xi(t)\;,
    \qquad
    \bigl(\lambda(s)\xi\bigr)(t) \coloneqq\xi(t-s)\;.
\end{align}
The operators $\lambda(s)$ form a unitary representation of
$\mathbb{R}$ satisfying the covariance relation
$\lambda(s)\pi_\theta(a)\lambda(s)^* =\pi_\theta(\theta_s(a))$. The
crossed product is the von Neumann algebra
\begin{align}
    \mathscr{N}\rtimes_\theta\mathbb{R}
    \coloneqq
    \left\{
    \pi_\theta(a),\lambda(s)
    \,\middle|\,
    a\in\mathscr{N},\ s\in\mathbb{R}
    \right\}''\;.
\end{align}
It enlarges $\mathscr{N}$ by adjoining unitaries that implement the
action $\theta$: even when $\theta_s$ is outer on $\mathscr N$, its
extension to the crossed product is inner.

The crossed product carries the \emph{dual action} $\hat\theta$ of
$\hat{\mathbb R}\simeq\mathbb R$, defined by
$\hat\theta_k(\pi_\theta(a))=\pi_\theta(a)$ and
$\hat\theta_k(\lambda(s))=e^{\rmi ks}\lambda(s)$; its fixed-point algebra
is $\pi_\theta(\mathscr N)$. Takesaki's duality theorem \cite{MR438149}
states that
\begin{equation}
    (\mathscr N\rtimes_\theta\mathbb R)\rtimes_{\hat\theta}\hat{\mathbb R}
    \simeq\mathscr N\vnotimes \mathcal B(L^2(\mathbb R))\;.
\end{equation}
A faithful normal semifinite weight $\psi$ on $\mathscr N$ induces the
\emph{dual weight} $\tilde\psi$ on the crossed product, which on elements
of the form \eqref{eq:hat_A} is given by
$\tilde\psi(\hat A^*\hat A)=\psi((A^*\cdot A)(0))$. Its modular group is
\begin{equation}
    \sigma^{\tilde\psi}_r(\pi_\theta(a))=\pi_\theta(\sigma^\psi_r(a))\;,\qquad
    \sigma^{\tilde\psi}_r(\lambda(s))=\lambda(s)\,\pi_\theta\bigl([D(\psi\circ\theta_s):D\psi]_r\bigr)\;,
\end{equation}
where $[D\psi_1:D\psi_2]_r$ is the Connes cocycle
\cite{takesaki2003theory}. In particular, if $\psi$ is a trace and
$\psi\circ\theta_s=e^{-\kappa s}\psi$, then
$[D(\psi\circ\theta_s):D\psi]_r=e^{-\rmi\kappa rs}$.

\subsection{Types of crossed products} \label{App: types in cp}

We collect the facts used in the main text.

\paragraph{Type II$_1$ to type II$_\infty$.} Let $\mathscr R$ be a type
II$_1$ factor with trace $\tau$ and $\alpha:\mathbb R\curvearrowright
    \mathscr R$ a point-ultraweakly continuous action. Since the
normalized trace is unique, $\tau\circ\alpha_t=\tau$, and the dual weight
$\tilde\tau$ is a faithful normal semifinite trace on $\mathscr
    R\rtimes_\alpha\mathbb R$ with $\tilde\tau(\mathbf 1)=\infty$.
The general factoriality criterion requires full Connes spectrum and
ergodicity of the action on the center of the original algebra
\cite[Ch.~III, Corollary~3.4]{ConnesTakesaki:1977}. Since $\mathscr R$
is a factor, the second condition is automatic, so the crossed product
is a factor if and only if $\Gamma(\alpha)=\mathbb R$. Note that pointwise outerness of
$\alpha_t$, $t\neq0$, is not sufficient. A sufficient condition, used in
\cref{sec:cross_1}, is that $\alpha$ is ergodic and
$\operatorname{Sp}(\alpha)=\mathbb R$. In that case the crossed product
is a type II$_\infty$ factor (\cref{thm:IIinf}).

\paragraph{Type II$_\infty$ to type III$_1$.} Let $\mathscr N$ be a type
II$_\infty$ factor with faithful normal semifinite trace
$\tau_{\mathscr N}$, and $\theta:\mathbb R\curvearrowright\mathscr N$ an
action with
\begin{equation}
    \tau_{\mathscr{N}}\circ\theta_s = e^{-\kappa s}\tau_{\mathscr{N}}\;,
    \qquad \kappa\neq0\;.
\end{equation}
Then $\theta_s$ is outer for $s\neq0$ (inner automorphisms preserve the
trace), and the crossed product $\mathscr N\rtimes_\theta\mathbb R$ is a
factor of type III$_1$: its continuous core is $\mathscr
    N\vnotimes \mathcal B(L^2(\mathbb R))$, and its flow of weights is the
restriction of $\theta$ to the trivial center of $\mathscr N$
\cite{MR438149,ConnesTakesaki:1977}. Conversely, every type III$_1$
factor arises in this way from its continuous core.

\section{Inverted harmonic oscillator}\label{App: IHO}

In this appendix we summarize the spectral properties of the inverted
harmonic oscillator (IHO) used in the main text. For more details and
its connections to other systems, see
\cite{Subramanyan:2020fmx}.

The IHO Hamiltonian on $\mathfrak h=L^2(\mathbb R,d\lambda)$ is
\begin{equation}
    h \coloneqq \frac{1}{2}(p^2 - \lambda^2) = -\frac{1}{2}\partial_\lambda^2 - \frac{1}{2}\lambda^2\;.
\end{equation}
It is essentially self-adjoint on the Schwartz space. Consider the
linear canonical transformation (a rotation by $\pi/4$ in phase space)
\begin{equation}
    \lambda'\coloneqq\frac{\lambda+p}{\sqrt2}\;,\qquad p'\coloneqq\frac{p-\lambda}{\sqrt2}\;,
\end{equation}
which is implemented by a unitary (metaplectic) operator on $\mathfrak
    h$. A short computation gives
\begin{equation}
    \frac{1}{2}\left(\lambda'p'+p'\lambda'\right)=\frac12\left(p^2-\lambda^2\right)=h\;.
\end{equation}
Hence $h$ is unitarily equivalent to the generator of dilations
$D\coloneqq\frac12(\lambda p+p\lambda)$, and the IHO time evolution $e^{\rmi th}$
is unitarily equivalent to the dilation $\psi(\lambda)\mapsto
    e^{t/2}\psi(e^{t}\lambda)$, i.e.\ a squeezing in phase space along the
light-cone directions $\lambda\pm p$.

We compute the spectrum of $D$ using the Mellin transform. Decompose
$L^2(\mathbb R)=L^2(\mathbb R_{>0})\oplus L^2(\mathbb R_{<0})$, and map
each summand unitarily to $L^2(\mathbb R,dy)$ by
$\psi(\lambda)\mapsto e^{y/2}\psi(\pm e^y)$. Under this map $D$ becomes
$-\rmi\partial_y$, and after a Fourier transform in $y$, multiplication by
$E$. Therefore
\begin{equation}
    \mathfrak h\simeq L^2(\mathbb R,dE)\otimes\mathbb C^2\;,\qquad h\simeq E\otimes\mathbf 1\;,
\end{equation}
i.e.\ $h$ has purely absolutely continuous spectrum $\sigma(h)=\mathbb R$
with uniform multiplicity two. Equivalently, for every $E\in\mathbb R$
the time-independent Schr\"odinger equation
$(\partial^2_\lambda+\lambda^2)\phi^E=-2E\phi^E$ has two linearly
independent, non-normalizable (parabolic cylinder) solutions, which
serve as generalized eigenfunctions \cite{yuce2016self}. The two
summands in the Mellin decomposition are $\lambda'\gtrless0$, i.e.\ the
two light-cone directions in phase space; heuristically, the twofold
multiplicity corresponds to the two sides of the potential, or to
incoming and outgoing scattering states.

The fermions in the $c=1$ MQM fill only one side of the potential, so
it is also natural to consider $h$ on $L^2(\mathbb R_{>0},d\lambda)$ with
a Dirichlet or Neumann boundary condition at $\lambda=0$. The
Dirichlet operator is unitarily equivalent to the restriction of the
full-line Hamiltonian to odd functions, and the Neumann operator to
its restriction to even functions. The unitary maps from the half-line space to the full-line odd and
even subspaces are given by the corresponding extensions, each
with normalization factor $1/\sqrt2$. The parity operator $P:\psi(\lambda)\mapsto
    \psi(-\lambda)$ acts on phase space as the rotation by $\pi$, and hence
commutes with the metaplectic rotation above; in the rotated variables
it acts as $\lambda'\to-\lambda'$, exchanging the two summands
$L^2(\mathbb R_{>0})$ and $L^2(\mathbb R_{<0})$ of the Mellin decomposition,
on which $D$ acts in the same way. Therefore the odd (even) subspace is
unitarily equivalent to $\{(\psi,\mp\psi)\}\simeq L^2(\mathbb R,dy)$, on which
$h$ acts as $-\rmi\partial_y$. Consequently, the IHO on the half-line with
Dirichlet or Neumann boundary conditions has purely absolutely
continuous spectrum $\mathbb R$ with multiplicity one, i.e.\ a scale-free
spectrum in the sense of \cref{ass:h}.

The absolute continuity of the spectrum implies, by the
Riemann--Lebesgue lemma, that $(f,e^{\rmi th}g)\to0$ as $t\to\pm\infty$
for all $f,g\in\mathfrak h$, which is the origin of the mixing property
of \cref{lem:mixing}. The uniform multiplicity implies the existence
of the dilation $V_s$ of \cref{lem:dilation}, which in the
$(y,\mathbb C^2)$-representation above acts as a rescaling of the
Fourier variable conjugate to $y$.

\bibliographystyle{utphys}
\bibliography{emergence}

\end{document}